\documentclass[aps,pre,reprint,floatfix,superscriptaddress,amsmath,amssymb,aps,nofootinbib]{revtex4-2}
\usepackage{amsmath,amssymb,bm,mathtools}
\usepackage{graphicx}
\usepackage{dcolumn}
\usepackage{bm}
\usepackage{mathrsfs}
\usepackage{amsthm}
\usepackage{amsmath}
\usepackage{hyperref}
\usepackage{latexsym}
\usepackage{array}
\usepackage{xcolor}
\usepackage{physics}
\usepackage{color}
\usepackage{multirow}
\usepackage{booktabs}
\hypersetup{colorlinks=true, linkcolor=blue, urlcolor=blue, citecolor=magenta}
\newcommand{\X}{\bm X}
\newcommand{\n}{\bm n}
\newcommand{\con}{\bm\nu}
\newcommand{\tang}{\bm t}
\newcommand{\ph}{\bm\phi}
\newcommand{\kb}{\bar\kappa}
\newcommand{\dA}{\,\mathrm dA}
\newcommand{\ds}{\,\mathrm ds}
\newcommand{\dx}{\,\mathrm dx}

\newcommand{\D}{\Delta_s}
\newcommand{\CD}{\widetilde\Delta_s}

\newcommand{\R}{\mathbb R}
\newcommand{\Q}{\mathcal Q}
\newcommand{\Per}{\operatorname{Per}}
\newcommand{\ddim}{\mathrm{d}}

\graphicspath{{figures/}}
\theoremstyle{definition}
\newtheorem{theorem}{Theorem}

\begin{document}
\title{Exact composition-space control of multicomponent membrane domains} 
\date{\today}
\author{Hao Wu}
\email{wuhao@wiucas.ac.cn}
\affiliation{Zhejiang Key Laboratory of Soft Matter Biomedical Materials, Wenzhou Institute, University of Chinese Academy of Sciences, Wenzhou, Zhejiang 325000, China}

\begin{abstract}
Lipid membranes phase-separate into compositionally distinct domains whose size and shape are governed by the line tension of their boundary, so controlling domains means controlling line tension at the constitutive level. We show that composition-gradient elasticity---the dependence of a membrane's composition stiffness on the composition itself---provides such a control: the equilibrium line tension is the minimum path cost in composition space, not the cost of any prescribed composition profile. An exactly solvable ternary model makes this quantitative. A single stiffness parameter raises the line tension by 40\% while leaving the coexisting compositions and the coexistence potential unchanged, and the interface width and the line tension scale in lockstep with a universal ratio, so a measured interface width fixes the line tension. The same parameter change contracts a circular membrane domain by about 3.4\% and increases its bending deflection. This composition-controlled tension is mechanically distinct from the boundary work of Gaussian-rigidity contrast, which acts through a line bending moment and a normal force; three natural transmission conditions at a smooth interface keep the two contributions separate. The results form a quantitative constitutive chain from a measurable composition stiffness to line tension and then to domain shape, offering a design route for multi-component membranes and model cell systems.
\end{abstract}
\maketitle

\section{Introduction}

A membrane domain boundary carries two mechanically distinct forms of energy. Composition gradients create line tension by penalizing the transition between coexisting material states. A difference in Gaussian rigidity creates boundary work through curvature, including a line moment. These contributions can act on the same domain, but they are not interchangeable: one is controlled by a metric in composition space, and the other by the curvature cofactor on the membrane. The central question addressed here is how this distinction can be used to control domain shape quantitatively.

Experiments on model membranes have established the physical relevance of fluid domains, line tension, curvature coupling, and domain-induced deformation \cite{Baumgart2003,VeatchKeller2002,Baumgart2005,Ursell2009}. Sharp-domain theories assign elastic constants to each phase and line energy to their common curve \cite{JulicherLipowsky1996}. Diffuse-interface theories instead resolve the transition with composition fields \cite{CahnHilliard1958,Taniguchi1996,Wu2018,Jiang2000,WuOuYang2025}. Surface phase-field computation and sharp-interface variational formulations connect these descriptions to membrane shape \cite{ElliottStinner2010,ElliottStinner2013,Barrett2018}. The general first variation and the transport-compatible boundary conditions used below are established in the companion articles \cite{PaperI,PaperII}.

Composition stiffness is a material property in its own right, measurable in principle from compositional fluctuations or scattering and designable through mixing. For several independent fractions, the scalar gradient coefficient becomes a symmetric positive matrix. This matrix defines both the surface gradient energy and a distance in composition space. The corresponding interfacial energy is a weighted path length, with the equilibrium line tension obtained only after minimization over paths \cite{Modica1987,Baldo1990,ZunigaSternberg2016}. A stationary profile along an arbitrary curve is therefore insufficient to determine the minimum line tension. This path optimization is the first main result of the present article.

We introduce an exactly solvable ternary constitutive model in which the minimizing path is curved and globally determined. Its gradient matrix has the form $B^TB+0.03I$. A single parameter $\alpha$ changes the longitudinal composition cost without changing the two bulk compositions, the coexistence potential, or the prescribed bending constants. The exact results are
\begin{equation}
\widehat\tau_\alpha=\frac{1+0.4\alpha}{12},
\qquad
w_{10-90}=(1+0.4\alpha)\ln9.
\label{eq:intro-exact-scaling}
\end{equation}
Here $\widehat\tau_\alpha$ is the equilibrium line tension in units of $\tau_*$ (Eq.~\eqref{eq:scaledtension}), and $w_{10-90}$ is the 10--90 composition-crossing width of the equilibrium profile in units of the layer width $\epsilon$ (both scalings are defined in Eqs.~\eqref{eq:scaledtension} and \eqref{metric:eq:ternary-profile-width}). Thus the same constitutive parameter produces linear scaling of line tension and of the interface 10--90 width. Increasing $\alpha$ from zero to one raises line tension by $40\%$.

The second main result is the mechanical response to that change. In the full-geometry circular equilibrium with $d=0$, the domain radius decreases by approximately $3.40\%$, while the center deflection increases in magnitude. Line tension enters the radius equation through interface length, whereas Gaussian-rigidity contrast changes the inclination energy through $\mathscr D=A_q-B_q+d/x$. This gives an explicit constitutive route from composition-gradient elasticity to domain radius and membrane deflection.

The analysis also supplies three general structures. A fixed-surface variational limit identifies the domain energy under stated two-well assumptions. The Gaussian term approaches a line distribution containing both a bending moment and a normal force. Their combination with mean-curvature and line-length variations gives the moment, normal-force, and in-surface-force conditions at a continuously tangent interface. The Gaussian operator remains finite on a cylinder, extending the exact response established in Ref.~\cite{PaperI}.

Finally, analytic small-slope Bessel solutions, independent spatial minimization, full-geometry shooting and collocation, and joint diffuse-interface solutions connect the constitutive model across descriptions. The finite-slope corrections scale as $\delta^2$ for radius and $\delta^3$ for center height within the computed axisymmetric family. The narrow-layer construction reduces width while retaining finite line tension. These exact and asymptotic relations provide scaling laws for the stated model and geometry, with coefficients fixed explicitly by the constitutive functions.

\section{Model, composition coordinates, and geometric conventions}
\label{sec:model}

\subsection{Surface geometry}

Let $\X(u^1,u^2)$ be an oriented immersion, with tangent vectors $\bm e_i=\partial_i\X$, metric $g_{ij}=\bm e_i\cdot\bm e_j$, inverse metric $g^{ij}$, and area element $dA=\sqrt{\det g}\,du^1du^2$. We define
\begin{align}
L_{ij}&=\n\cdot\partial_i\partial_j\X,
&J&=g^{ij}L_{ij},
&K&=\det(L_i{}^j).
\label{eq:curvatures}
\end{align}
Thus $\partial_i\n=-L_i{}^j\bm e_j$. An outward-oriented sphere has $J=-2/R$ and $K=R^{-2}$. An upward-oriented graph $z=h(x,y)$ has $J=\Delta h$ to first order in its slope. These statements use the same definition of $L$.

The surface Laplacian and curvature cofactor are
\begin{equation}
\begin{aligned}
\D f&=\nabla_i(g^{ij}\nabla_jf),&
C^{ij}&=Jg^{ij}-L^{ij},\\
\CD f&=\nabla_i(C^{ij}\nabla_jf).
\end{aligned}
\end{equation}
The Codazzi identity $\nabla_iL^{ij}=\nabla^jJ$ gives $\nabla_iC^{ij}=0$. Consequently $\CD f=C^{ij}\nabla_i\nabla_jf$. In an orthonormal principal frame, $L=\operatorname{diag}(k_1,k_2)$ and $C=\operatorname{diag}(k_2,k_1)$. This definition is finite when one principal curvature vanishes.

For $\delta\X=v\n$, differentiation of the metric and the second fundamental form gives
\begin{align}
\delta g^{ij}&=2vL^{ij},&
\delta(dA)&=-Jv\dA,
\label{eq:geometryvariations1}\\
\delta J&=\D v+(J^2-2K)v,&
\delta K&=\CD v+JKv.
\label{eq:geometryvariations2}
\end{align}

\subsection{Independent fractions and material functions}

For $N=m+1$ constituents, use $m$ independent dimensionless fractions:
\begin{equation}
\ph=(\phi_1,\ldots,\phi_m),\qquad
\phi_N=1-\sum_{a=1}^{m}\phi_a.
\label{eq:simplex}
\end{equation}
The admissible set is the compact simplex
\begin{equation}
\Q=\{\ph\in\R^m:\phi_a\geq0,\ \sum_a\phi_a\leq1\}.
\label{eq:Q}
\end{equation}
Latin indices $i,j$ refer to surface coordinates; $a,b,c$ refer to composition coordinates. Repeated indices are summed. Interior Euler--Lagrange equations apply where all fractions are positive. At a hard boundary of $\Q$, admissible composition variations instead give the corresponding variational inequality.

The classical strong equations below use a $C^4$ immersion, $C^2$ composition fields and bending coefficients, and a $C^1$ gradient matrix. The variational energy theorem states its own weaker material assumptions. The dimensional free energy is
\begin{align}
\mathcal F[\X,\ph]
={}&\int_\Sigma\Big[G(J,K,\ph)+\lambda-\mu_a\phi_a
\nonumber\\*
&\hspace{1.5em}+\frac12\Gamma_{ab}(\ph)
\nabla_i\phi_a\nabla^i\phi_b\Big]\dA+pV,
\label{eq:functional}\\
G={}&\frac{\kappa(\ph)}2[J-c(\ph)]^2
+\kb(\ph)K+w(\ph).
\label{eq:density}
\end{align}
The constrained amounts are $N_a=\int_\Sigma\phi_a\dA$. For a constant molecular area $a_m$, the molecular exchange chemical potential is $a_m\mu_a$. Here $w$ contains the local material and mixing contributions, as in composition-dependent Helfrich descriptions \cite{WuOuYang2025}. The matrix $\Gamma$ is symmetric and positive definite on the independent composition coordinates. The constants $\mu_a$ are exchange chemical potentials when the component amounts are fixed. The coefficient $\lambda$ represents an area multiplier or an imposed tension contribution. For a closed surface, $p$ multiplies the enclosed volume. In the open, clamped example below the pressure is zero and no enclosed-volume functional is introduced. Table~\ref{tab:units} summarizes the dimensions of the invariant geometric and material quantities.

\begin{table}[t]
\caption{Dimensions of invariant quantities. $E$ and $L$ denote energy and length. Coordinate components of tensors inherit the units of the chosen surface coordinates; curvature dimensions refer to an orthonormal frame. 
}
\label{tab:units}
\begin{ruledtabular}
\begin{tabular}{lll}
Quantity & Meaning & Dimension\\
\hline
$J,c,k_n,k_g,t_g$ & curvatures & $L^{-1}$\\
$K$ & Gaussian curvature & $L^{-2}$\\
$\kappa,\kb,\Gamma_{ab}$ & elastic coefficients & $E$\\
$w,\lambda,\mu_a,U$ & surface densities & $EL^{-2}$\\
$\tau,\tau_*$ & line-energy scales & $EL^{-1}$\\
$p$ & pressure coefficient & $EL^{-3}$\\
$v,\eta,\epsilon$ & displacements and width & $L$\\
$\phi_a,\alpha,\beta$ & composition parameters & $1$\\
\end{tabular}
\end{ruledtabular}
\end{table}

If a gradient density is specified in all $N$ fractions using a matrix $\Gamma^{\mathrm{full}}_{AB}$, it must first be restricted to Eq.~\eqref{eq:simplex}. With $D_{Aa}=\partial\phi_A/\partial\phi_a$, the reduced matrix is
\begin{equation}
\Gamma_{ab}=D_{Aa}\Gamma^{\mathrm{full}}_{AB}D_{Bb},
\quad
D_{Na}=-1,\quad D_{ba}=\delta_{ba}.
\label{eq:pullback}
\end{equation}
For example, $\frac12\sum_A\gamma_A|\nabla\phi_A|^2$ gives $\Gamma_{ab}=\gamma_a\delta_{ab}+\gamma_N$. The chemical-potential differences are $\mu_a=\widehat\mu_a-\widehat\mu_N$. These reductions keep the composition constraint in both the energy and its derivatives.

\subsection{Physical content of the separate energy terms}

The four parts of the density $G$ answer different physical questions. The coefficient $\kappa(\ph)$ multiplies a quadratic measure of curvature relative to the preferred value $c(\ph)$. It therefore weights both local bending and local composition through the product $\kappa(\ph)[J-c(\ph)]^2$. Expanding that product gives
\begin{equation}
\begin{aligned}
\frac{\kappa(\ph)}2[J-c(\ph)]^2
={}&\frac{\kappa(\ph)}2J^2
-\kappa(\ph)c(\ph)J \\
{}&+\frac{\kappa(\ph)c(\ph)^2}2.
\label{eq:bending-square-physical}
\end{aligned}
\end{equation}
The first term is the symmetric bending energy, the second couples composition directly to total curvature, and the third changes the local composition potential. All three terms must be retained when $\kappa$ or $c$ varies. In particular, differentiation of $G$ with respect to $\phi_a$ produces the combination in Eq.~\eqref{eq:Ga}; it is not obtained by differentiating $\kappa$ alone.

The Gaussian coefficient $\kb(\ph)$ has a different role. On a closed homogeneous surface with fixed topology, the integral of $K$ is topological. On a composition domain, however, the coefficient can take different values on the two sides of an interface. The domain contribution then depends on the boundary geometry. This is why a spatially uniform Gaussian rigidity and a Gaussian-rigidity contrast are not interchangeable in the calculations below. The local term $w(\ph)$ contains the composition potential and any regular surface-energy offset. When two phases coexist, the corresponding affine chemical-potential subtraction is performed before the interfacial potential $U$ is defined.

The gradient term measures material inhomogeneity rather than curvature. Its quadratic form is positive because $\Gamma$ is positive definite. For a composition increment $\delta\ph$, the quantity $\Gamma_{ab}\delta\phi_a\delta\phi_b$ assigns a local squared length in composition space. The same quadratic form therefore controls two operations that are often treated separately: variation of the diffuse energy with respect to composition, and measurement of the length of a composition path. This dual use is the reason the line-tension formula in Sec.~\hyperref[sec:paths]{IV} contains $\Gamma$ under a square root.

The multiplier terms specify the thermodynamic ensemble. A fixed amount $N_a$ and a prescribed exchange chemical potential are related by the corresponding Legendre term $-\mu_aN_a$. Similarly, $\lambda$ and $p$ multiply the geometric quantities appropriate to the selected area and volume conditions. These terms do not supply a transport equation. The present calculations are static, and the composition fields are varied subject to the stated constraints. In the reservoir-controlled circular example, the constant grand-potential offsets are fixed by Eq.~\eqref{ce:coexistence}; no phase-area multiplier is introduced there.

The distinction between a surface gradient and a three-dimensional gradient is also essential. The composition is defined only on $\Sigma$, so $\nabla_i\phi_a$ contains derivatives along its tangent directions. A normal displacement changes the inverse metric and the area element even when the material values $\phi_a$ are held fixed in surface coordinates. Equation~\eqref{eq:normalgradient} records precisely these two geometric changes. The composition derivatives of $\Gamma$ belong instead to Eq.~\eqref{eq:composition}, where the material field itself is varied.

\section{Variation of a composition-dependent gradient matrix}
\label{sec:variation}

\subsection{Composition equation}

At fixed geometry, let $\delta\phi_a=\zeta_a$. The product rule gives
\begin{align}
\delta f_{\rm gr}
={}&\frac12\Gamma_{bc,a}\zeta_a
\nabla_i\phi_b\nabla^i\phi_c
+\Gamma_{ab}\nabla^i\phi_b\nabla_i\zeta_a.
\label{eq:gradientvariation}
\end{align}
The factor in the second term follows by relabeling the two differentiated field factors and using $\Gamma_{ab}=\Gamma_{ba}$. The surface divergence theorem then gives
\begin{align}
\delta_{\ph}\mathcal F
={}&\int_\Sigma\mathcal E_a\zeta_a\dA
+\int_{\partial\Sigma}\nu_i\Gamma_{ab}
\nabla^i\phi_b\,\zeta_a\ds,
\label{eq:fieldwork}\\
\mathcal E_a
={}&G_{,a}-\mu_a
+\frac12\Gamma_{bc,a}
\nabla_i\phi_b\nabla^i\phi_c
-\nabla_i(\Gamma_{ab}\nabla^i\phi_b).
\label{eq:composition}
\end{align}
Thus $\mathcal E_a=0$ in the interior of composition space. A freely varying composition on a physical edge satisfies
\begin{equation}
\nu_i\Gamma_{ab}\nabla^i\phi_b=0.
\label{eq:naturalcomposition}
\end{equation}
This is the natural composition boundary condition of the static energy. Since $\Gamma$ is invertible, it is equivalent to $\partial_\nu\phi_a=0$ when every component is free at the edge.

Expanding the divergence and symmetrizing the two gradient indices yields
\begin{align}
\mathcal E_a^{\rm gr}
={}&-\Gamma_{ab}\D\phi_b
-A_{abc}\nabla_i\phi_b\nabla^i\phi_c,
\label{eq:christoffelvariation}
\end{align}
where $A_{abc}=(\Gamma_{ab,c}+\Gamma_{ac,b}-\Gamma_{bc,a})/2$. Let $\Gamma^{da}$ denote the inverse matrix in composition space. The coefficients $\Gamma^{da}A_{abc}$ are the connection coefficients of the composition metric. Their appearance expresses the change in the cost of a composition gradient as the material state moves through $\Q$. The index-by-index relabeling steps behind Eq.~\eqref{eq:christoffelvariation} are recorded in Appendix~\ref{app:gradient-algebra}.

For one independent fraction, Eq.~\eqref{eq:composition} reduces to
\begin{align}
\mathcal E_{\phi}^{\rm gr}
=-\gamma\D\phi-\frac{\gamma'}2|\nabla_s\phi|^2.
\label{eq:scalarvariation}
\end{align}
For the Helfrich density in Eq.~\eqref{eq:density}, its material derivative is
\begin{equation}
G_{,a}=
\frac{\kappa_{,a}}2(J-c)^2-\kappa c_{,a}(J-c)
+\kb_{,a}K+w_{,a}.
\label{eq:Ga}
\end{equation}
Equations~\eqref{eq:composition} and \eqref{eq:Ga} therefore contain both the curvature dependence of the local material preference and the dependence of the gradient penalty on composition.

\subsection{Normal equation and boundary work}

For the partial shape derivative, the pullback of each fraction to the reference coordinates is fixed: $\delta\phi_a=0$. The global area and composition constraints are represented by $\lambda$ and $\mu_a$ in the augmented functional. Only the inverse metric and area element vary in the gradient term. Substituting Eq.~\eqref{eq:geometryvariations1} gives
\begin{equation}
\delta f_{\rm gr}\dA+f_{\rm gr}\delta(dA)
=\Gamma_{ab}
\left(L^{ij}-\frac J2g^{ij}\right)
\nabla_i\phi_a\nabla_j\phi_b\,v\dA.
\label{eq:normalgradient}
\end{equation}
Let $M=\kappa(J-c)$. Substitution of Eq.~\eqref{eq:geometryvariations2}, followed by two integrations by parts, gives the normal coefficient
\begin{align}
\mathcal E_n={}&
\D M+\CD\kb+(J^2-2K)M
\nonumber\\*
&-J\left[\frac{\kappa}2(J-c)^2+w+\lambda-\mu_a\phi_a\right]+p
\nonumber\\*
&+\Gamma_{ab}\left(L^{ij}-\frac J2g^{ij}\right)
\nabla_i\phi_a\nabla_j\phi_b.
\label{eq:normal}
\end{align}
The assembly is direct: expanding the mean-curvature square and collecting the mean, Gaussian, and area variations gives the local coefficient of $v$, and the gradient term $\Gamma_{ab}(L^{ij}-\frac J2g^{ij})\nabla_i\phi_a\nabla_j\phi_b\,v$ contains both the inverse-metric variation and the area variation of $f_{\rm gr}$. 
The area variation of $f_{\rm loc}$ is already contained in $-Jvf_{\rm loc}$, so no local density is counted twice. The two Gaussian algebraic terms in the integrated coefficient are $\kb JKv$ from $\delta K$ and $-Jv\kb K$ from $\delta(dA)$. Their sum is zero pointwise. No integration by parts is used in this cancellation.

Integration by parts moves the derivative terms onto the material coefficients, using $\nabla_iC^{ij}=0$ at both steps. 
Combining the remaining local terms gives Eq.~\eqref{eq:normal}, and collecting the two line integrals gives Eq.~\eqref{eq:curvatureboundary}. Thus the derivative operator $\CD\kb$, the algebraic cancellation, and the boundary moment all follow from the same unexpanded variation.

Before an edge condition is imposed, the curvature work is
\begin{align}
\delta\mathcal F_{\partial\Sigma}^{\rm curv}
=\int_{\partial\Sigma}\big[
&M\partial_\nu v-v\partial_\nu M
\nonumber\\*
&+\kb\nu_iC^{ij}\nabla_jv
-v\nu_iC^{ij}\nabla_j\kb\big]\ds.
\label{eq:curvatureboundary}
\end{align}
A clamped edge fixes $v$ and $\partial_\nu v$. An internal phase boundary requires the transmission calculation in Sec.~\ref{sec:transmission}.

For several fractions, the product-rule expansions of $\D M$ and $\CD\kb$ in the first and second terms of Eq.~\eqref{eq:normal} supply the mixed derivatives needed in a numerical implementation. 

An active surface reparametrization transports each scalar by $\delta\phi_a=\xi^i\nabla_i\phi_a$. The full density changes by a surface divergence. Subtracting this transported composition variation from a tangential embedding variation at fixed coordinate labels gives $\mathcal E_i^{\rm tan}=-\mathcal E_a\nabla_i\phi_a$. This identity records the dependence of the tangential bulk equation on the composition equations. 

\section{Coexistence, profiles, and path-dependent line tension}
\label{sec:paths}

\subsection{Coexistence subtraction and the first integral}

Consider a locally planar transition, parameterized by physical distance $x$ normal to its centerline. Let $f_0(\ph)$ be the local free-energy density appropriate to the chosen thermodynamic ensemble. Two coexisting interior compositions $\ph^A,\ph^B$ share an exchange chemical potential $\bm\mu$ and a tangent-plane intercept $\omega$:
\begin{equation}
\begin{aligned}
\nabla_{\ph} f_0(\ph^A)&=\nabla_{\ph} f_0(\ph^B)=\bm\mu,\\
f_0(\ph^A)-\bm\mu\cdot\ph^A
&=f_0(\ph^B)-\bm\mu\cdot\ph^B=\omega.
\end{aligned}
\end{equation}
Define the excess potential $U(\ph)=f_0(\ph)-\bm\mu\cdot\ph-\omega$. The interfacial calculation assumes $U\geq0$ on the relevant composition set and $U(\ph^A)=U(\ph^B)=0$. Subtracting $\omega$ is necessary for a finite energy on an infinite interval.

The one-dimensional excess functional is
\begin{equation}
\mathcal T[\ph]=
\int_{\R}\left[
\frac12\Gamma_{ab}(\ph)\phi_a'\phi_b'+U(\ph)\right]\dx.
\label{eq:onedimensional}
\end{equation}
Equation~\eqref{eq:composition} gives
\begin{equation}
U_{,a}+\frac12\Gamma_{bc,a}\phi_b'\phi_c'
-(\Gamma_{ab}\phi_b')'=0.
\label{eq:profileEL}
\end{equation}
Multiplying by $\phi_a'$ and expanding the derivative shows that
\begin{equation}
\frac{\ddim}{\ddim x}
\left[\frac12\Gamma_{ab}\phi_a'\phi_b'-U\right]=0.
\label{eq:firstintegralderivative}
\end{equation}
Multiplying Eq.~\eqref{eq:profileEL} by $\phi_a'$ and relabeling the cubic dummy indices shows that $\ddim U/\ddim x$ equals the $x$ derivative of the gradient density. 
Their difference is the conserved quantity in Eq.~\eqref{eq:firstintegralderivative}. The endpoint conditions $\ph\to\ph^{A,B}$ and $\ph'\to0$ determine the constant as zero. Hence
\begin{equation}
\frac12\Gamma_{ab}(\ph)\phi_a'\phi_b'=U(\ph).
\label{eq:equipartition}
\end{equation}
This relation remains valid for a composition-dependent matrix.

\subsection{Metric length and minimizing paths}

For any profile, completing the nonnegative square $\frac12(\sqrt{\Gamma_{ab}\phi_a'\phi_b'}-\sqrt{2U})^2\geq0$ gives
\begin{equation}
\mathcal T[\ph]\geq
\int_{\mathcal P}\sqrt{2U(\ph)}\,
\sqrt{\Gamma_{ab}(\ph)\,\ddim\phi_a\,\ddim\phi_b}.
\label{eq:pathbound}
\end{equation}
Equality holds for the parametrization in Eq.~\eqref{eq:equipartition}. Minimizing over paths therefore defines
\begin{equation}
\tau=
\inf_{\mathcal P:\ph^A\to\ph^B}
\int_{\mathcal P}\sqrt{2U}\,
\sqrt{\Gamma_{ab}\,\ddim\phi_a\,\ddim\phi_b}.
\label{eq:tension}
\end{equation}
The metric $2U\Gamma$ is degenerate at the wells. A path integral along a chosen curve is its transition cost; it equals the equilibrium line tension only when that curve minimizes Eq.~\eqref{eq:tension}. This distinction is resolved analytically in the ternary example below.

\subsection{Scalar normalization and interface width}

For a constant scalar coefficient $\gamma$ and
\begin{equation}
U(\phi)=\frac{a_0}{2}\phi^2(1-\phi)^2,\qquad a_0>0,
\label{eq:quartic}
\end{equation}
Eq.~\eqref{eq:equipartition} separates into the logistic profile with width $\ell_w=\sqrt{\gamma/a_0}$, and integration of Eq.~\eqref{eq:tension} gives $\tau=\sqrt{\gamma a_0}/6$. 
The factor $1/2$ in Eq.~\eqref{eq:quartic} fixes both constants. A width also requires a stated convention: the distance between $\phi=0.1$ and $0.9$ is $2\ell_w\log9$, while the inverse slope at the center is $4\ell_w$.

For the illustrative variable coefficient $\gamma(\phi)=\gamma_0(1+b_\gamma\phi)^2$, with $b_\gamma>-1$, separation of Eq.~\eqref{eq:equipartition} instead gives the implicit profile and the tension $\tau=\frac{\sqrt{\gamma_0a_0}}{12}(2+b_\gamma)$. 

\subsection{A scaling that retains finite line tension}

Let $\epsilon$ be a physical length and let $\tau_*$ have units of energy per length. Write the interfacial part as
\begin{equation}
F_\epsilon^{\rm int}=
\tau_*\int_\Sigma\left[
\frac{\epsilon}{2}\widehat\Gamma_{ab}(\ph)
\nabla_i\phi_a\nabla^i\phi_b+
\frac{\widehat U(\ph)}{\epsilon}\right]\dA,
\label{eq:scaledinterface}
\end{equation}
where $\widehat\Gamma$ and $\widehat U$ are dimensionless. In the general density, this means $w=w_{\rm reg}+\tau_*\widehat U/\epsilon$; the bounded regular part is retained separately from the scaled potential. Thus the physical gradient matrix is $\Gamma^{(\epsilon)}=\tau_*\epsilon\widehat\Gamma$ and the physical potential is $U^{(\epsilon)}=\tau_*\widehat U/\epsilon$. Rescaling $x=\epsilon z$ removes $\epsilon$ from the one-dimensional energy. The line tension is
\begin{equation}
\tau=\tau_*\widehat\tau,\qquad
\widehat\tau=\inf_{\mathcal P}
\int_{\mathcal P}\sqrt{2\widehat U}\,
\sqrt{\widehat\Gamma_{ab}\,\ddim\phi_a\,\ddim\phi_b}.
\label{eq:scaledtension}
\end{equation}
This scaling narrows the layer while preserving its integrated cost. In the following energy limit, the Helfrich density remains of order one and the leading potential in Eq.~\eqref{eq:scaledinterface} is independent of curvature. Curvature-dependent leading potentials define a different line energy whose own variation must be retained.

\section{A ternary interface with an exactly determined minimum line tension}
\label{metric:sec:ternary}

The following constitutive example is introduced here to connect the vector
composition equations to a computable line tension.  Its coefficients are
dimensionless illustrative parameters, with $z=x/\epsilon$. The symbols $U$ and $\Gamma$ in this section denote the dimensionless functions $\widehat U$ and $\widehat\Gamma$ of Eq.~\eqref{eq:scaledinterface}. We construct a ternary example whose two wells and minimizing path lie
strictly inside the composition simplex and whose line tension can be
evaluated in closed form. Introduce skew coordinates
\begin{equation}
u=\phi_1,\qquad \upsilon=\phi_2-f(u),\qquad \phi_3=1-\phi_1-\phi_2,
\label{metric:eq:uv}
\end{equation}
so that $\upsilon$ measures the departure from a curved valley
$\phi_2=f(u)$, and set
\begin{equation}
U(u,\upsilon)=8d_0(u)^2+\frac{\beta}{2}\upsilon^2,
\qquad \beta=2,
\label{metric:eq:ternary-potential}
\end{equation}
with
\begin{equation}
\begin{aligned}
a&=0.15,\quad b=0.65,\quad D=b-a=0.50,\\
d_0(u)&=(u-a)(b-u),\quad
f(u)=0.20+0.8d_0(u).
\label{metric:eq:curved-valley}
\end{aligned}
\end{equation}
The wells $U=0$ sit at $(\phi_1,\phi_2,\phi_3)=(0.15,0.20,0.65)$ and $(0.65,0.20,0.15)$, and the valley bottom $\upsilon=0$ joins them.

\begin{figure*}[t]
\centering
\includegraphics[width=\textwidth]{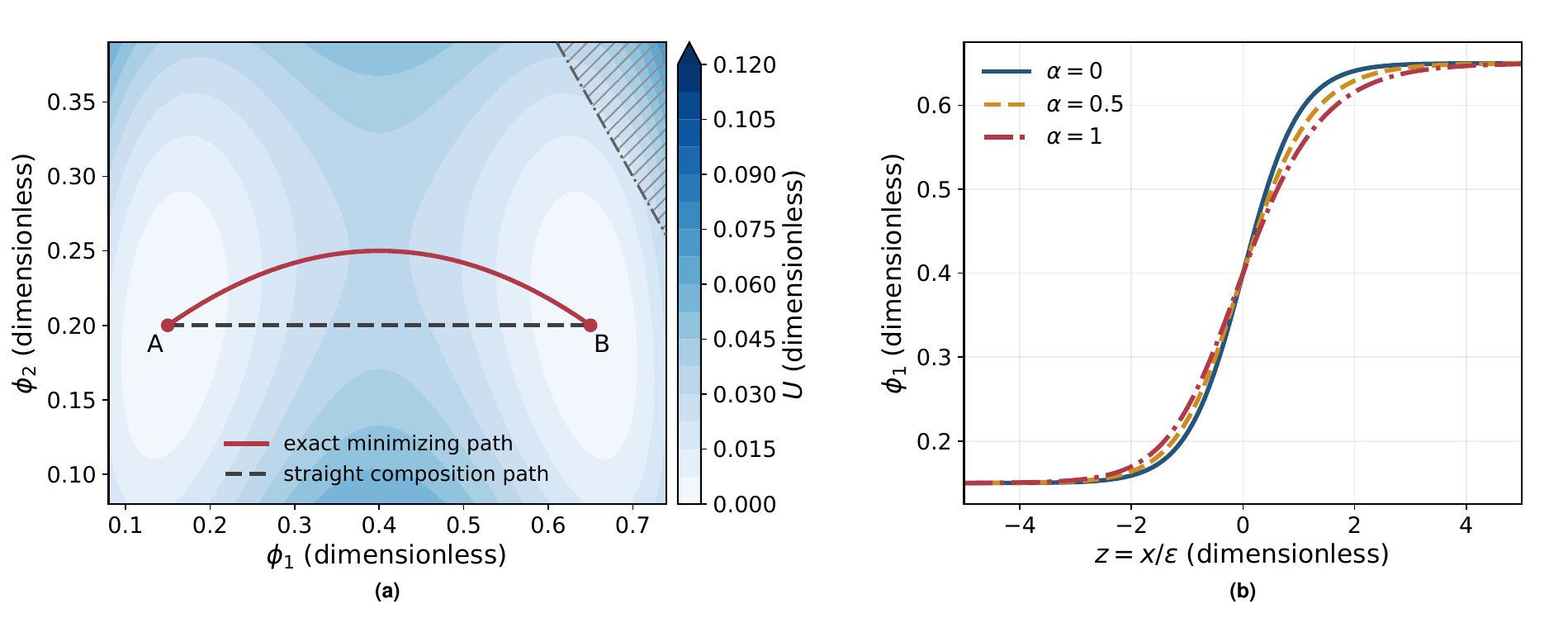}
\caption{Composition-dependent gradient elasticity in the ternary model.
(a)~Curved path between two compositions. The globally minimizing path is $\phi_2=f(\phi_1)$, proved by
Eq.~\eqref{metric:eq:global-path-bound}.  The dashed segment joins the same two bulk compositions.  The color scale gives the local coexistence potential evaluated on a $231\times201$ grid covering the entire panel. The hatched region satisfies $\phi_1+\phi_2>1$ and lies outside the composition simplex; its colors show the algebraic extension of the same potential, not admissible physical compositions. (b)~Greater gradient cost broadens the interface. Profiles obtained from the monotone implicit formula \eqref{metric:eq:ternary-profile-implicit}.  Every axis is dimensionless; $z=x/\epsilon$ is distance across the interface in units of the width parameter.}
\label{metric:fig:path-profiles}
\end{figure*}

It remains to check that these points and the path between them stay in the
interior of the simplex. Along $\phi_2=f(u)$, $0.20\le\phi_2\le0.25$ and
$\mathrm d[u+f(u)]/\mathrm du=1+f'(u)\in[0.6,1.4]$, so
$u+f(u)\le b+f(b)=0.85$ and $\phi_3\ge0.15>0$; in particular $|f'|\le0.96$
on the whole simplex, which is used below in Eq.~\eqref{eq:ternarySPD}.

For $0\leq\alpha\leq1$, choose
\begin{equation}
g_\alpha(u)=1+\alpha u,\qquad
\Gamma_\alpha=
\begin{pmatrix}
g_\alpha^2+f'^2&-f'\\
-f'&1
\end{pmatrix}.
\label{metric:eq:ternary-matrix}
\end{equation}
Its geometric meaning follows from $\mathrm d\upsilon=\mathrm d\phi_2-f'\mathrm du$:
\begin{equation}
\Gamma_{ab}\,\mathrm d\phi_a\,\mathrm d\phi_b
=g_\alpha(u)^2\,\mathrm du^2+\mathrm d\upsilon^2.
\label{metric:eq:ternary-metric-identity}
\end{equation}

The determinant is $g_\alpha^2$ and the trace is $g_\alpha^2+f'^2+1$. On the full simplex, $g_\alpha\geq1$ and $|f'|\leq0.96$, so
\begin{equation}
\lambda_{\min}(\Gamma_\alpha)
\geq\frac{g_\alpha^2}{g_\alpha^2+f'^2+1}
\geq\frac1{2+0.96^2}>0.03.
\label{eq:ternarySPD}
\end{equation}

An explicit representation in the requested positive form is
\begin{align}
A_\Gamma&=g_\alpha^2+f'^2-0.03,\nonumber\\*
B&=\begin{pmatrix}
\sqrt{A_\Gamma}&-f'/\sqrt{A_\Gamma}\\
0&\sqrt{0.97-f'^2/A_\Gamma}
\end{pmatrix},\nonumber\\*
\Gamma_\alpha&=B^TB+0.03I.
\label{eq:ternaryB}
\end{align}
The radicands are positive on the entire simplex. 

The parameter $\alpha$ changes the cost of composition variation along the
curved valley.  The potential and both bulk compositions remain fixed.  Even
at $\alpha=0$, the matrix in the original mole-fraction coordinates varies
with $u$ because $f'$ varies.

For any admissible composition path, Eqs.~\eqref{metric:eq:ternary-potential}
and~\eqref{metric:eq:ternary-metric-identity} give
\begin{align}
\mathcal L_U
&=\int\sqrt{16d_0(u)^2+\beta \upsilon^2}
       \sqrt{g_\alpha^2\dot u^2+\dot \upsilon^2}\,\mathrm dt
\nonumber\\*
&\geq4\int |d_0(u)|g_\alpha(u)|\dot u|\,\mathrm dt
\nonumber\\*
&\geq4\int_a^b d_0(u)g_\alpha(u)\,\mathrm du.
\label{metric:eq:global-path-bound}
\end{align}
The last inequality follows by applying the fundamental theorem of calculus to
a primitive of the nonnegative function $4|d_0(u)|g_\alpha(u)$ and then using
$\int|h|\geq|\int h|$.  It therefore also covers paths that reverse direction
or leave the strip $a\leq u\leq b$.
The path $\upsilon=0$ with monotonically increasing $u$ attains both inequalities; the detailed quadrature and the global path estimate are recorded in Appendix~\ref{app:ternary-algebra}.
It is a global minimum among all paths in the simplex, with
\begin{align}
\widehat\tau_\alpha
&=4\int_a^b(u-a)(b-u)(1+\alpha u)\,\mathrm du
\nonumber\\*
&=\frac{2D^3}{3}
\left[1+\frac{\alpha(a+b)}{2}\right]
=\frac{1+0.4\alpha}{12}.
\label{metric:eq:exact-ternary-tau}
\end{align}
The potential confines the minimizing path to a curved valley, while the
gradient matrix fixes the speed at which this path is traversed across the
membrane interface. Figure~\ref{metric:fig:path-profiles}(a) shows the minimizing path in the composition plane, and Fig.~\ref{metric:fig:path-profiles}(b) shows the resulting composition profiles for $\alpha=0$, $0.5$, and $1$.

\begin{figure*}[t]
\centering
\includegraphics[width=\textwidth]{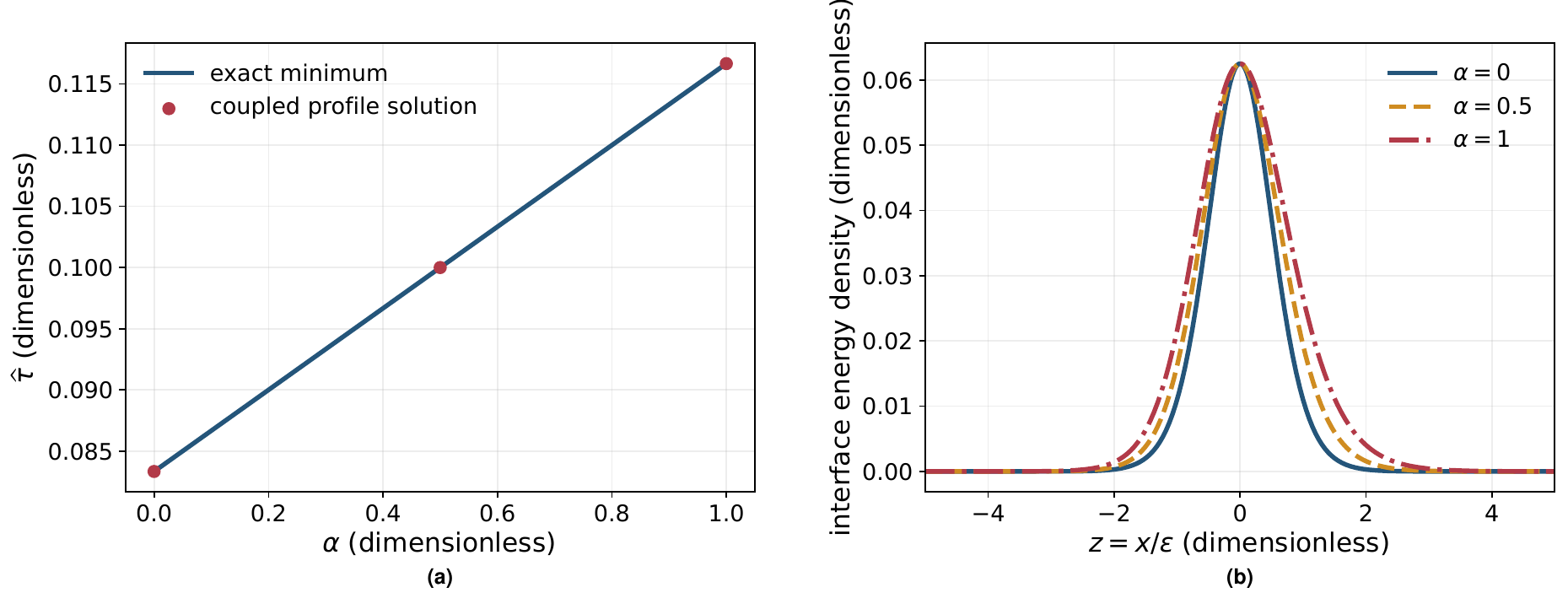}
\caption{Line energy and interfacial energy distribution at fixed coexistence
potential. (a)~Exact line tension. The exact minimum $\widehat\tau_\alpha=(1+0.4\alpha)/12$ is shown
with numerical solutions of the coupled composition equations.  Numerical
integrals use $-8\leq z\leq8$; the largest omitted tail energy is
$1.025\times10^{-9}$. (b)~Energy is distributed over a wider interval. The total interfacial energy density equals $2U$
along each profile.  All plotted quantities are dimensionless.}
\label{metric:fig:tension-energy}
\end{figure*}

With the origin chosen by $u(0)=(a+b)/2$, the increasing profile satisfies
\begin{equation}
\frac{\mathrm du}{\mathrm dz}=\frac{4d_0(u)}{1+\alpha u},
\qquad \phi_2(z)=f(u(z)).
\label{metric:eq:ternary-profile-ode}
\end{equation}
Partial fractions give its implicit expression:
\begin{align}
z={}&\frac{1}{4D}\left[
(1+\alpha a)\ln\frac{u-a}{D/2}
-(1+\alpha b)\ln\frac{b-u}{D/2}\right].
\label{metric:eq:ternary-profile-implicit}
\end{align}
For $\alpha=0$ this becomes
$u(z)=a+D/[1+\exp(-2z)]$.
The normalized fraction $\vartheta_c=(u-a)/D$ changes from $0.1$ to $0.9$ over
\begin{equation}
w_{10-90}=(1+0.4\alpha)\ln9.
\label{metric:eq:ternary-profile-width}
\end{equation}
Thus the same parameter increases both the line tension and this specified
width measure.  Their ratio $w_{10-90}/\widehat\tau_\alpha=12\ln9\simeq26.37$
is independent of $\alpha$, so the two linear laws form one locked scaling
relation rather than two separate fits.  Width is defined here by two
composition levels, so it is unambiguous even when the two exponential tails
have different decay lengths.

The full two-field boundary-value equations were also solved numerically.
On $-8\leq z\leq8$, the maximum composition differences from
Eq.~\eqref{metric:eq:ternary-profile-implicit} were
$2.2\times10^{-11}$, $1.8\times10^{-8}$, and $3.4\times10^{-9}$ for
$\alpha=0$, $0.5$, and $1$, respectively.  The numerical and analytical energy
integrals on that same finite interval differ by less than $9\times10^{-14}$.
The omitted tails are evaluated separately; the largest omitted energy is
$1.025\times10^{-9}$ at $\alpha=1$. These analytical and numerical results are plotted in Fig.~\ref{metric:fig:tension-energy}.

\section{The domain energy on a fixed surface}
\label{sec:energylimit}

The path cost has a precise role as the coefficient of interface length. The following statement is a fixed-surface extension of the weighted-distance construction used in phase-transition theory \cite{Modica1987,Baldo1990}. 

\begin{theorem}
Let $\Sigma$ be a compact connected smooth surface without boundary, and let $\Q\subset\R^m$ be compact and convex with nonempty interior. Suppose that $\Gamma$ is continuous, symmetric, and uniformly positive definite on $\Q$. Let $U\geq0$ be continuous with exactly two zeros $\ph^A\ne\ph^B$. Let $G_0(x,\ph)$ be continuous on $\Sigma\times\Q$. Define
\begin{align}
F_\epsilon[\ph]
=\int_\Sigma\left[
\frac\epsilon2\Gamma_{ab}(\ph)\nabla_i\phi_a\nabla^i\phi_b
+\frac{U(\ph)}\epsilon+G_0(x,\ph)\right]\dA
\label{eq:theoremF}
\end{align}
on $H^1(\Sigma;\Q)$, and set it equal to $+\infty$ otherwise. Then its variational energy limit as $\epsilon\downarrow0$, in $L^1(\Sigma)$, is
\begin{align}
F_0[\ph_0]
={}&\tau\Per_\Sigma(A)
+\int_A G_0(x,\ph^A)\dA
\nonumber\\*
&+\int_{\Sigma\setminus A}G_0(x,\ph^B)\dA,
\label{eq:limitingdomainenergy}
\end{align}
when $\ph_0=\ph^A\chi_A+\ph^B\chi_{\Sigma\setminus A}$ and $A$ has finite perimeter. It is $+\infty$ for all other fields. The coefficient $\tau$ is the infimum of the path cost in Eq.~\eqref{eq:tension}. Every bounded-energy sequence has an $L^1$-approaching subsequence, every approaching sequence satisfies the lower bound, and every finite-energy limit admits a sequence attaining that bound.
\label{thm:energylimit}
\end{theorem}

The three statements in the last sentence specify the compactness, lower bound, and recovery properties of the variational limit. The proof does not require existence of a shortest path or an infinite-line stationary profile. A path whose cost is arbitrarily close to $\tau$ suffices for the upper construction.

The central lower estimate uses the truncated weighted distance
\begin{equation}
q(\ph)=\min\{d_U(\ph^A,\ph),\tau\},
\label{eq:distancephase}
\end{equation}
where $d_U$ is obtained by minimizing the integrand in Eq.~\eqref{eq:tension} between its arguments. The local metric inequality and Young's inequality give
\begin{align}
|\nabla_s q(\ph)|
&\leq\sqrt{2U(\ph)}
\sqrt{\Gamma_{ab}(\ph)\nabla_i\phi_a\nabla^i\phi_b}
\nonumber\\*
&\leq\frac\epsilon2\Gamma_{ab}\nabla_i\phi_a\nabla^i\phi_b
+\frac{U}{\epsilon}.
\label{eq:BVboundmain}
\end{align}
Bounded energy also gives $\int_\Sigma U(\ph_\epsilon)\dA=O(\epsilon)$. Since the two wells are the only zeros, the composition approaches one of them almost everywhere along a subsequence. The total variation of $q$ then gives $\tau\Per_\Sigma(A)$.

For the upper construction, parameterize a near-minimizing composition path using the regularized speed associated with $U+\rho$, where $\rho>0$. This produces a finite-width profile that is constant at the wells outside a finite interval. Insert that profile into the signed distance from a smooth phase boundary, scaled by $\epsilon$. The surface area Jacobian tends uniformly to one on the shrinking tube. Approximation of finite-perimeter sets and a diagonal choice of path accuracy, $\rho$, and $\epsilon$ complete the construction. 

On a fixed smooth membrane, the Helfrich density is a bounded continuous choice of $G_0$. Restoring dimensions therefore gives
\begin{equation}
F_{\rm domains}
=\sum_{\alpha=A,B}\int_{\Sigma_\alpha}G_\alpha\dA
+\tau|\mathcal C|.
\label{eq:domainfunctional}
\end{equation}
The hypotheses control the composition layer on a specified surface. The mechanically varied domain problem below is defined directly by Eq.~\eqref{eq:domainfunctional}; its interface conditions follow from that energy. The separate Gaussian-work statement in the next section supplies the distributional form on a fixed smooth geometry. Results for varying surfaces, such as the axisymmetric theory of Helmers \cite{Helmers2015}, require an additional geometric admissibility class.

\subsection{From a composition layer to line-tension work}
\label{GSTm:section}

A direct virtual-work calculation connects the variable gradient matrix to
geometric line tension. For the interfacial energy
\begin{equation}
 F_\epsilon^{\rm int}=\tau_*\int_\Sigma
 \left(\frac\epsilon2\Gamma_{ab}\nabla_i\phi_a\nabla^i\phi_b
       +\frac{U}{\epsilon}\right)dA,
 \label{GSTm:energy}
\end{equation}
the stress conjugate to a change of the surface metric is
\begin{align}
 T_\epsilon^{ij}=\tau_*\biggl[
 &\left(\frac\epsilon2\Gamma_{ab}\nabla_k\phi_a\nabla^k\phi_b
       +\frac U\epsilon\right)g^{ij}
 \nonumber\\*
 &-\epsilon\Gamma_{ab}\nabla^i\phi_a\nabla^j\phi_b\biggr].
 \label{GSTm:stress}
\end{align}
Let $r$ be signed geodesic distance from a smooth closed interface, and
consider a prepared layer $\boldsymbol\phi_\epsilon=\boldsymbol q(r/\epsilon)$.
Assume its one-dimensional profile satisfies equipartition and has finite
energy $\widehat\tau$. In the layer, the two terms normal to the interface
cancel exactly, leaving stress along the parallel curves. With integrable
tails and negligible energy in the extension to the bulk phases, this gives
\begin{equation}
 T_\epsilon^{ij}\,dA
 \rightharpoonup \tau t^it^j\,ds,
 \qquad \tau=\tau_*\widehat\tau.
 \label{GSTm:stress-limit}
\end{equation}
Here $\mathbf t$ is the tangent to the limiting interface. A minimizing
profile identifies $\tau$ with the equilibrium line tension in the
composition-space distance formula.

For a smooth ambient displacement $\mathbf V$, at fixed material composition,
\begin{align}
 \delta F_\epsilon^{\rm int}[\mathbf V]
 &=\int_\Sigma T_\epsilon^{ij}\mathbf e_i\cdot\partial_j\mathbf V\,dA
 \nonumber\\*
 &\longrightarrow\tau\int_{\mathcal C}\mathbf t\cdot\partial_s\mathbf V\,ds
 =-\tau\int_{\mathcal C}(k_n v+k_g\eta)\,ds.
 \label{GSTm:work-limit}
\end{align}
The last equality uses $\mathbf V=v\mathbf n+\eta\boldsymbol\nu$
up to a curve reparametrization. Thus the same composition-space metric
that determines the interface energy also supplies its geometric line force.
The proof uses a specified one-dimensional layer and its equipartition.
These profile assumptions are additional to the hypotheses of the general energy-limit theorem. 

\section{Gaussian-rigidity contrast and interfacial virtual work}
\label{sec:gaussianwork}

\subsection{A distributional identity on a smooth surface}

\begin{figure*}[t]
\centering
\includegraphics[width=\textwidth]{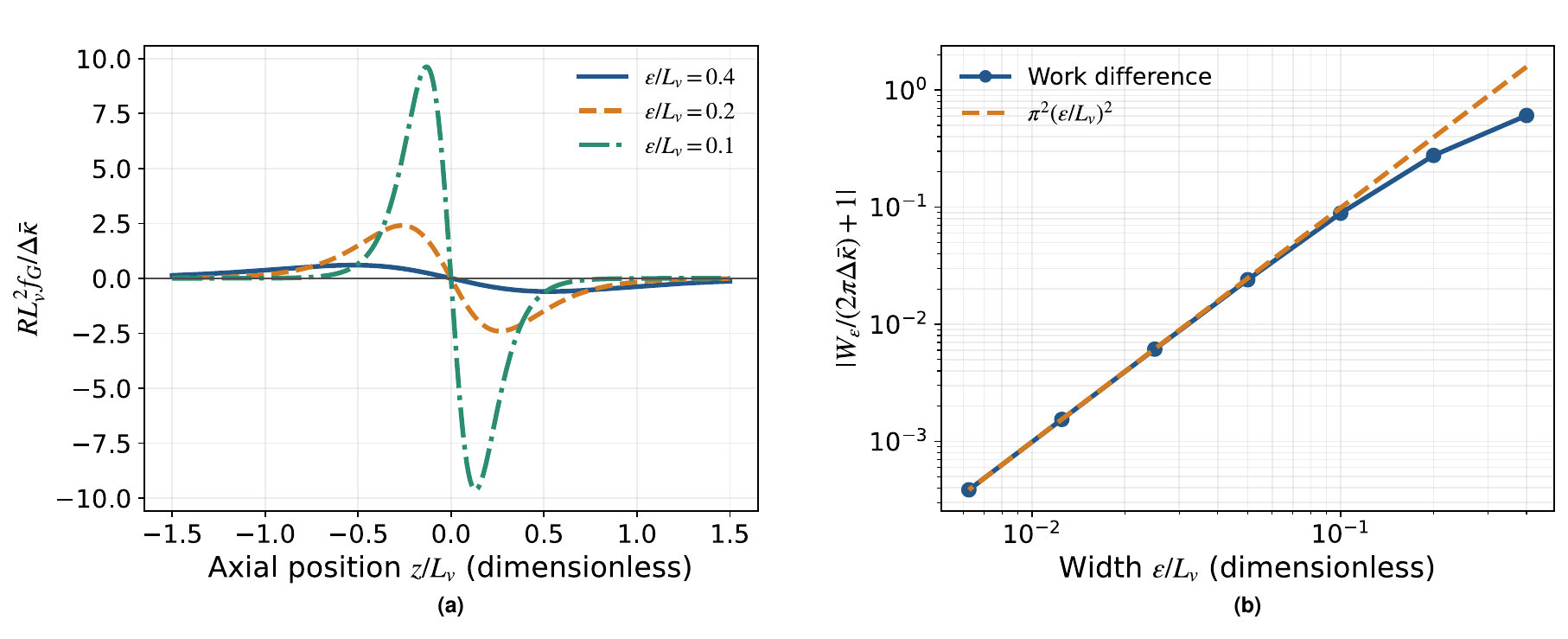}
\caption{Gaussian contribution to the normal energy variation on a cylinder. (a)~Normal variation across a narrow layer. The scaled density $RL_v^2\widetilde\Delta_s\kb_\epsilon/[\kb]$ for several interface widths has positive and negative parts. (b)~Finite work on a smooth displacement. The virtual work for $v=z\exp(-z^2/L_v^2)$ approaches the finite line-moment value. The plotted absolute difference from that value is compared with its leading $\pi^2(\epsilon/L_v)^2$ behavior. All axes are dimensionless.}
\label{fig:gaussianwork}
\end{figure*}

Let a smooth closed curve $\mathcal C$ separate a fixed smooth closed surface into $A$ and $B$. Define $[q]=q_A-q_B$ and take $\con$ to point out of $A$ into $B$. Suppose
\begin{equation}
\kb_\epsilon\longrightarrow
\kb_0=\kb_A\chi_A+\kb_B\chi_B
\quad\hbox{in }L^1(\Sigma).
\label{eq:kbarlimit}
\end{equation}
For every smooth test displacement $v$, self-adjointness and the divergence theorem give
\begin{align}
\int_\Sigma v\CD\kb_\epsilon\dA
&=\int_\Sigma\kb_\epsilon\CD v\dA
\nonumber\\*
&\longrightarrow[\kb]\int_A\CD v\dA
\nonumber\\*
&=[\kb]\int_{\mathcal C}\nu_iC^{ij}\nabla_jv\ds.
\label{eq:weakgaussian}
\end{align}
The omitted constant contribution is $\kb_B\int_\Sigma\CD v\dA=0$. Moreover, the absolute difference from the limiting work is at most
\begin{equation}
\|\kb_\epsilon-\kb_0\|_{L^1(\Sigma)}
\|\CD v\|_{L^\infty(\Sigma)}.
\label{eq:weakbound}
\end{equation}
Thus the statement needs only the indicated material-field approach and the fixed smooth geometry. It does not require an interfacial equilibrium profile.

Along the curve define
\begin{equation}
\begin{aligned}
k_n&=L(\tang,\tang),& k_\nu&=L(\con,\con),\\
t_g&=L(\tang,\con),& k_g&=\partial_s\tang\cdot\con.
\label{eq:curvegeometry}
\end{aligned}
\end{equation}
Here $\tang$ is a unit tangent. Since $J=k_n+k_\nu$, the cofactor satisfies $C(\con,\con)=k_n$ and $C(\con,\tang)=-t_g$. Equation~\eqref{eq:weakgaussian} is therefore
\begin{align}
\mathcal W_G[v]
=[\kb]\int_{\mathcal C}
\big(k_n\partial_\nu v+(\partial_st_g)v\big)\ds.
\label{eq:linework}
\end{align}
The two coefficients multiply independent boundary displacement and rotation data. The $k_n\partial_\nu v$ term is the work of a line bending moment. The $\partial_st_g$ term contributes to the normal line force. All coefficients here use the energy-variation convention $\delta F=\mathcal W$; a restoring elastic force is the negative variational derivative.

The corresponding energy has a geometric content. With the stated outward conormal, Gauss--Bonnet reads
\begin{equation}
\int_AK\dA=2\pi\chi(A)+\int_{\mathcal C}k_g\ds.
\label{eq:GB}
\end{equation}
Consequently, for fixed topology, the contrast part of the Gaussian energy contains $[\kb]\int_{\mathcal C}k_g\ds$. Its dependence on geodesic curvature explains the sensitivity of phase boundaries to substrate geometry used in Ref.~\cite{Fonda2020}. By comparison, the composition layer contributes $\tau\int_{\mathcal C}\ds$. Both are energies on the same curve, with distinct geometric integrands.

\subsection{A cylindrical example with a finite line moment}

Consider an outward-oriented cylinder of radius $R$ and a phase boundary at $z=0$, with $A=\{z<0\}$. For a circumferential curve, $k_n=-1/R$, $t_g=0$, and $K=0$. An axially varying modulus therefore gives
\begin{equation}
\CD\kb_\epsilon=-\frac1R\frac{d^2\kb_\epsilon}{dz^2},
\quad
\mathcal W_G[v]=-[\kb]R^{-1}\int_{\mathcal C}\partial_zv\ds.
\label{eq:cylinder}
\end{equation}
The energy of the unperturbed cylinder has zero Gaussian density, but a normal displacement changes that density and produces the moment in Eq.~\eqref{eq:cylinder}.

For $\kb_\epsilon=\kb_B+[\kb]/(1+e^{z/\epsilon})$ and $v(z)=z e^{-z^2/L_v^2}$, the normalized work approaches $-1$:
\begin{equation}
\frac{\mathcal W_{G,\epsilon}[v]}{2\pi[\kb]}
=-1+\pi^2(\epsilon/L_v)^2+O((\epsilon/L_v)^4).
\label{eq:cylworkasymptotic}
\end{equation}
The integral of the variation density is zero, while its first axial moment is $-2\pi[\kb]$. Figure~\ref{fig:gaussianwork} displays this signed layer and its integrated action. 

\section{Natural transmission conditions for a moving domain boundary}
\label{sec:transmission}

The domain energy admits a membrane with a continuous tangent plane across $\mathcal C$ and different one-sided curvatures. Assume the domains are smooth up to the interface. The common tangent plane and the common space curve imply common $k_n$ and $t_g$, whereas $k_{\nu,A}$ and $k_{\nu,B}$ may differ. In each phase write
\begin{equation}
\begin{aligned}
f_\alpha&=\frac{\kappa_\alpha}2(J_\alpha-c_\alpha)^2
+\kb_\alpha K_\alpha+\sigma_\alpha, \\
M_\alpha&=\kappa_\alpha(J_\alpha-c_\alpha), \\
m_\alpha&=M_\alpha+\kb_\alpha k_n.
\label{eq:sharpdensity}
\end{aligned}
\end{equation}
The constants $\sigma_\alpha$ include the area and reservoir contributions appropriate to the chosen ensemble. This notation is local to the domain model.

Let the curve displacement be $v\n+\eta\con$, and let $\theta=-\delta\n\cdot\con$ be its common normal rotation. Differentiation of the one-sided normal fields gives the compatibility relation
\begin{equation}
\partial_\nu v_\alpha=\theta-\eta k_{\nu,\alpha}.
\label{eq:rotationcompatibility}
\end{equation}
In particular, the two normal derivatives of $v$ differ when a moving curve crosses a jump in $k_\nu$. Summing the two curvature boundary terms, adding the transported-domain contribution $[f]\eta$, and using
\begin{equation}
\delta|\mathcal C|=-\int_{\mathcal C}(k_n v+k_g\eta)\ds
\label{eq:lengthvariation}
\end{equation}
gives
\begin{align}
\delta F_{\mathcal C}=\int_{\mathcal C}\big\{
&[m]\theta
+\big(-[\partial_\nu M]+[\kb]\partial_st_g-\tau k_n\big)v
\nonumber\\*
&+\big([f-mk_\nu]-\tau k_g\big)\eta\big\}\ds.
\label{eq:transmissionwork}
\end{align}
The three free variations produce
\begin{align}
[M]+[\kb]k_n&=0,
\label{eq:momentcondition}\\
-[\partial_\nu M]+[\kb]\partial_st_g-\tau k_n&=0,
\label{eq:normalforcecondition}\\
[f-mk_\nu]-\tau k_g&=0.
\label{eq:conormalforcecondition}
\end{align}
These are the moment, normal-force, and in-surface-force conditions. They agree with the established $C^1$ two-phase conditions after the curvature and conormal conventions are aligned \cite{JulicherLipowsky1996,Barrett2018}. Using $K=k_nk_\nu-t_g^2$ in the last equation gives the explicit form
\begin{align}
\left[
\frac\kappa2(J-c)^2-Mk_\nu-\kb t_g^2+\sigma
\right]-\tau k_g=0.
\label{eq:conormalexpanded}
\end{align}
The term $-[mk_\nu]$ in Eq.~\eqref{eq:conormalforcecondition} follows from the rotation compatibility, since $m_A\partial_\nu v_A-m_B\partial_\nu v_B=[m]\theta-[mk_\nu]\eta$.

Within each constant-composition domain, the normal bulk equation is
\begin{align}
0={}&\D M_\alpha+(J_\alpha^2-2K_\alpha)M_\alpha
\nonumber\\*
&-J_\alpha\left[\frac{\kappa_\alpha}2(J_\alpha-c_\alpha)^2
+\sigma_\alpha\right]+p.
\label{eq:sharpbulk}
\end{align}
The phase Gaussian constants act through the interface conditions. A pinned curve fixes $\eta$ and is supported by the corresponding constraint force. A free physical edge has the one-sided conditions $m=0$, $-\partial_\nu M+\kb\partial_st_g-\tau k_n=0$, and $f-\tau k_g=0$, consistent with the free-edge variation \cite{Capovilla2002}. 

\section{A circular domain coupled to membrane curvature}
\label{sec:circular}

An explicit equilibrium example connects the line energy to a measurable
membrane deformation.  Circular-domain descriptions have previously been
used to study budding and domain-induced deformation
\cite{JulicherLipowsky1996,Ursell2009}.  Here a clamped circular frame allows
both the Gaussian-rigidity contrast and the domain radius to enter a
solvable boundary-value problem.  The choice of thermodynamic ensemble is
part of the model: the membrane exchanges material with a reservoir,
whereas the frame radius $L$ is fixed.  Individual phase areas are therefore
free to change.

Let the membrane be the axisymmetric graph
\begin{equation}
 \bm X(r,\theta)=(r\cos\theta,r\sin\theta,h(r)),
 \qquad 0\leq r\leq L,
 \label{ce:graph}
\end{equation}
with upward normal.  Phase $A$ occupies $0<r<R$, and phase $B$ occupies
$R<r<L$.  Both phases have bending rigidity $\kappa>0$.  Their preferred
total curvatures are $c_A=c$ and $c_B=0$.  The Gaussian rigidities may differ;
write $\Delta\bar\kappa=\bar\kappa_A-\bar\kappa_B$.  The constant surface
grand-potential densities are chosen as
\begin{equation}
 \lambda_A=\sigma-\frac{\kappa c^2}{2},
 \qquad \lambda_B=\sigma,
 \qquad \sigma\geq0.
 \label{ce:coexistence}
\end{equation}
Consequently the flat phases have the same grand-potential density
$\sigma$.  Equation~\eqref{ce:coexistence} specifies a reservoir condition;
it does not impose either phase area.  There is no pressure difference or
external transverse load.

The unexpanded energy, relative to a flat homogeneous membrane, is
\begin{equation}
\begin{split}
 E={}&\sum_{\alpha=A,B}\int_{\Sigma_\alpha}
 \left[\frac{\kappa}{2}(J-c_\alpha)^2
       +\bar\kappa_\alpha K+\lambda_\alpha\right]dA\\
 &-\pi\sigma L^2+2\pi\tau R.
\end{split}
\label{ce:fullenergy}
\end{equation}
The phase line is the horizontal circle
$\bm X(R,\theta)$, whose length is exactly $2\pi R$.  Thus its line energy
has no factor involving $h'(R)$.  The frame conditions are
$h(L)=h'(L)=0$.  Regularity at the center requires $h'(0)=0$ and a bounded
curvature.

\begin{figure*}[t]
 \includegraphics[width=0.98\textwidth]{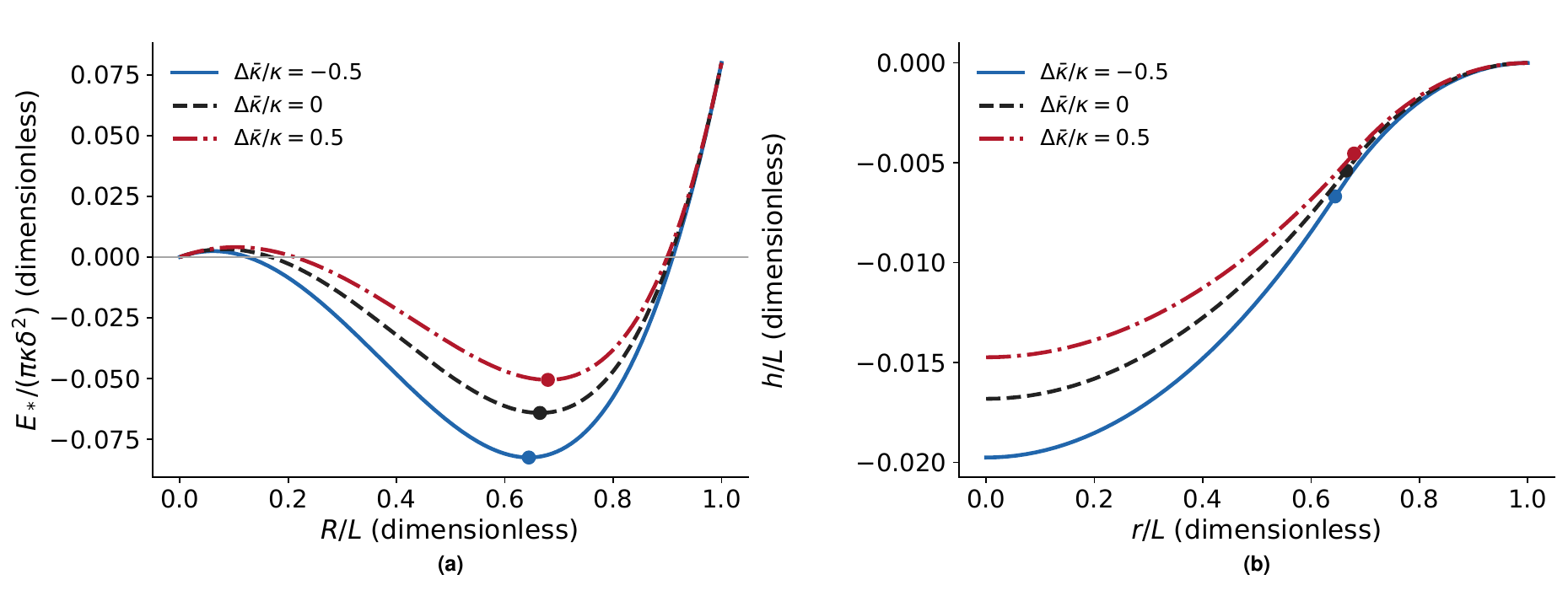}
\caption{ Coupled radius and shape equilibrium at
 $q=1$, $\delta=0.2$, and $t=0.04$.
 (a)~Coupled radius equilibrium. The height-minimized energy for three Gaussian-rigidity differences.
 Dots identify the local minima in the circular family.  The horizontal
 line is the excess energy of either homogeneous phase.
 The continuous curves describe $0<R<L$, where an internal phase line
 remains present.
 (b)~Equilibrium membrane profiles. The corresponding membrane profiles; dots mark the phase boundary.
 All axes use dimensionless quantities.}
 \label{ce:figequilibrium}
\end{figure*}

Set $s=h'(R)$ and introduce
\begin{equation}
 \begin{gathered}
 D_rh=h''+\frac{h'}r,\qquad \delta=cL,\\
 q=L\sqrt{\frac{\sigma}{\kappa}},\qquad
 d=\frac{\Delta\bar\kappa}{\kappa},\qquad
 t=\frac{\tau}{\kappa c^2L}.
 \end{gathered}
 \label{ce:dimensionless}
\end{equation}
For $\delta\ll1$, $h/L=O(\delta)$, and fixed $q,d,t$, expansion of
Eq.~\eqref{ce:fullenergy} gives
\begin{align}
 E_2={}&\pi\kappa\int_0^L r(D_rh)^2\,dr
       +\pi\sigma\int_0^L r(h')^2\,dr
       -2\pi\kappa cRs \notag\\*
     &+\pi\Delta\bar\kappa s^2+2\pi\tau R,
 \label{ce:quadraticenergy}
\end{align}
with an energy difference of order $\kappa\delta^4$ for smooth scaled
profiles.  The Gaussian term in this expression is the expansion of the
exact boundary contribution
\begin{equation}
 E_G=2\pi\Delta\bar\kappa
       \left(1-\frac1{\sqrt{1+s^2}}\right).
 \label{ce:exactgaussian}
\end{equation}
The same Gaussian-rigidity difference that enters the cofactor line work
therefore controls the inclination energy of the circular phase boundary.

Write $Q_\alpha=D_rh_\alpha$ and let a prime denote differentiation with
respect to $r$.  Variation of Eq.~\eqref{ce:quadraticenergy} gives the bulk
equation
\begin{equation}
 \kappa D_r^2h_\alpha-\sigma D_rh_\alpha=0,
 \label{ce:bulk}
\end{equation}
together with continuity of $h$ and $h'$, and the three interface equations
\begin{align}
 \kappa(Q_A-c-Q_B)+\frac{\Delta\bar\kappa}{R}s&=0,
 \label{ce:moment}\\
 \kappa(Q_A'-Q_B')&=0,
 \label{ce:shear}\\
 \tau-\frac{\kappa R}{2}(Q_A^2-Q_B^2)
       -\frac{\Delta\bar\kappa}{R}s^2&=0.
 \label{ce:radial}
\end{align}
The first two equations arise from the height and slope variations at a
fixed interface.  The third follows from varying $R$ while preserving the
continuity of height and slope.  It supplies the missing equation that
couples line tension to the membrane shape.

The complete solution can be reduced to a single scalar equation.  Put
$x=R/L$ and define
\begin{equation}
\begin{aligned}
 A_q(x)&=q\frac{I_0(qx)}{I_1(qx)},\\
 B_q(x)&=q\frac{I_0(qx)K_1(q)+K_0(qx)I_1(q)}
                  {I_1(qx)K_1(q)-K_1(qx)I_1(q)},\\
 \mathscr D(x)&=A_q(x)-B_q(x)+\frac d x.
\end{aligned}
\end{equation}
Here $I_n$ and $K_n$ are modified Bessel functions.  The regular inner
solution and clamped outer solution obey
\begin{equation}
 LQ_A=A_q(x)s,\quad LQ_B=B_q(x)s,
 \quad s=\frac{\delta}{\mathscr D(x)}.
 \label{ce:slope}
\end{equation}
After minimizing over the height field at fixed $R$, the energy becomes
\begin{equation}
 e(x):=\frac{E_*(R)}{\pi\kappa\delta^2}
       =2tx-\frac{x}{\mathscr D(x)}.
 \label{ce:reduced}
\end{equation}
Equation~\eqref{ce:radial} is exactly $e'(x)=0$.  The dimensional minimized energy $E_*(R)$ still describes an internal phase line as $R\to L^-$ and tends to $2\pi\tau L$. The homogeneous $A$ disk is a separate state with no internal line and zero quadratic excess energy. The terms proportional to
$\tau$ and $\Delta\bar\kappa$ thus influence different parts of the same
equilibrium problem: line tension sets the radius through
Eq.~\eqref{ce:reduced}, whereas the Gaussian contrast changes the
inclination cost through $\mathscr D$.

\begin{figure*}[t]
 \includegraphics[width=0.98\textwidth]{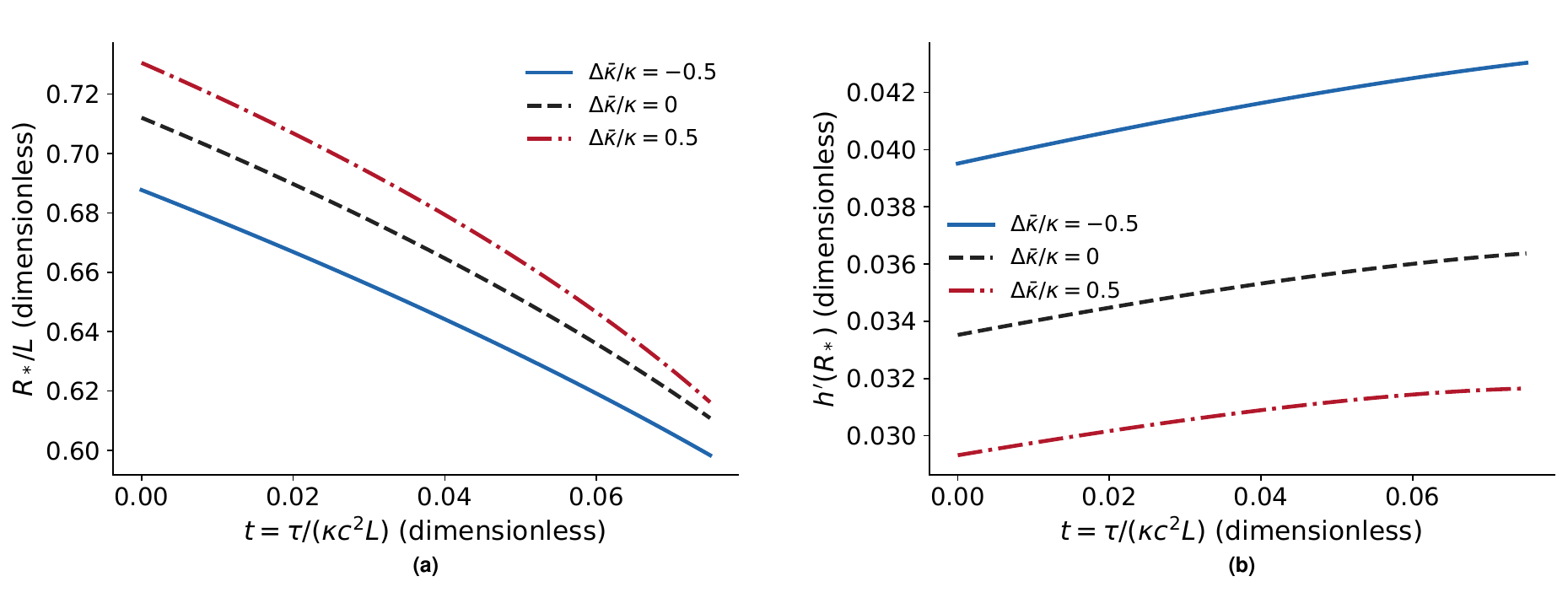}
\caption{ Dependence of the circular equilibrium on line tension at
 $q=1$ and $\delta=0.2$.
 (a)~Radius selected by line tension. Radius of the local energy minimum.
 (b)~Interface inclination. Inclination at its phase boundary.
 The three Gaussian contrasts are the same as in
 Fig.~\ref{ce:figequilibrium}.  The reservoir condition is fixed by
 Eq.~\eqref{ce:coexistence} throughout the comparison.
 All quantities are dimensionless.}
 \label{ce:figline}
\end{figure*}

For $d>-2$, the quadratic shape energy at fixed $R$ is strictly positive
for every nonzero admissible height perturbation.  Indeed,
\begin{equation}
 \begin{aligned}
 \int_0^R r(D_ru)^2\,dr
 \geq \frac{\bigl[\int_0^R rD_ru\,dr\bigr]^2}{R^2/2}=2[u'(R)]^2.
 \end{aligned}
 \label{ce:positive}
\end{equation}
Combining this inequality with the outer bending energy and the clamped
conditions proves strict positivity.  A radius with $e''(x)>0$ therefore
gives a strict local energy minimum within the axisymmetric graph family
with one circular interface.  This conclusion concerns the stated family
of admissible shapes and reservoir conditions.

At $q=0$, the Bessel expression has the explicit limit
\begin{equation}
 \begin{aligned}
 s&=\frac{\delta x(1-x^2)}{2+d(1-x^2)},\\
 e(x)&=2tx-\frac{x^2(1-x^2)}{2+d(1-x^2)}.
 \end{aligned}
\end{equation}
For $d=0$, stationarity reduces to
\begin{equation}
 2x^3-x+2t=0,
 \qquad e''(x)=6x^2-1.
 \label{ce:cubic}
\end{equation}
The local-minimum solution has $x>1/\sqrt6$.  At $t=0$ it is
$x=1/\sqrt2$.  Its energy is below that of either homogeneous phase for
$0\leq t<1/(6\sqrt3)$.  These values follow from the quadratic graph
energy and provide an exact reference for the numerical calculation.

Figure~\ref{ce:figequilibrium} gives an equilibrium calculation with
$q=1$, $\delta=0.2$, and $t=0.04$.  The radii and central heights are
\begin{equation}
\begin{array}{c|ccc}
 d&-0.5&0&0.5\\ \hline
 R_*/L&0.6442&0.6647&0.6794\\
 h(0)/L&-0.01975&-0.01682&-0.01474\\
 h'(R_*)&0.04163&0.03532&0.03089
\end{array}
\label{ce:numbers}
\end{equation}
The corresponding $e''$ values are $1.685$, $1.500$, and $1.345$.
All three energies are negative, so these circular solutions lie below
both homogeneous reference states.  In this parameter comparison,
increasing $\Delta\bar\kappa/\kappa$ from $-0.5$ to $0.5$ decreases the
interface inclination by approximately $26\%$ and the magnitude of the
central deflection by approximately $25\%$, while the selected radius
increases by approximately $5.5\%$.  The largest slope is $0.04163$, which
is consistent with the small-slope expansion.  Figure~\ref{ce:figline}
shows how changing the line tension shifts both radius and inclination.
The composition metric can enter this comparison directly through the
line tension calculated from the minimum path in composition space.

The numerical solution was also obtained by direct minimization over cubic Hermite height fields.  At $d=-0.5$, the absolute difference in $E_*/(\pi\kappa\delta^2)$ decreases from $5.07\times10^{-7}$ with four elements per phase to $3.87\times10^{-13}$ with 128 elements per phase.
The algebra of the exact circular-domain energy is recorded in Appendix~\ref{app:graph-algebra}.

\section{Equilibrium with the full graph geometry}
\label{sec:nonlinear}

\begin{table*}[t]
\caption{Circular-domain equilibria using the full graph geometry at $q=1$, $t=0.04$, and $\delta=cL=0.2$. $E$ is measured relative to the flat homogeneous disk. The interface radius is an unknown in each solve.}
\label{tab:nonlinear}
\begin{ruledtabular}
\begin{tabular}{rrrrr}
$d=\Delta\kb/\kappa$ & $R_*/L$ & $h(0)/L$ & $h'(R_*)$ & $E/(\pi\kappa\delta^2)$\\
\hline
$-0.5$ & $0.6442$ & $-0.01978$ & $0.04169$ & $-0.08262$\\
$0$ & $0.6647$ & $-0.01683$ & $0.03536$ & $-0.06425$\\
$0.5$ & $0.6794$ & $-0.01475$ & $0.03091$ & $-0.05061$\\
\end{tabular}
\end{ruledtabular}
\end{table*}

The same reservoir-controlled circular domain can be solved with the unexpanded curvature energy. This gives an independent geometrical equilibrium and determines the size of the corrections to the quadratic theory. Put $y=h'(r)$ and $w=(1+y^2)^{1/2}$. Direct evaluation of the metric and second fundamental form gives
\begin{align}
J&=\frac{y'}{w^3}+\frac{y}{rw},&
K&=\frac{y'y}{rw^4},&
dA&=rw\,dr\,d\vartheta.
\label{eq:exactgraphgeometry}
\end{align}
The identities $rwK=(1-w^{-1})'$ and $(\arctan y)'=y'/w^2$ permit the energy to be written as
\begin{align}
\frac E{2\pi}
&=\int_0^R\mathscr L_A\,dr
+\int_R^L\mathscr L_B\,dr+\mathscr B(R,y_R),
\label{eq:exactradialenergy}\\
\mathscr L_\alpha
&=\frac{\kappa r(y')^2}{2w^5}
+\frac{\kappa y^2}{2rw}+\sigma r(w-1)
\nonumber\\*
&\hspace{1em}+\kappa c_\alpha(\arctan y-y),
\label{eq:exactradialL}\\
\mathscr B(R,y_R)
&=\tau R+\Delta\kb(1-w_R^{-1})
-\kappa cR\arctan y_R.
\label{eq:exactradialB}
\end{align}
The bending cross term integrates to zero because the common bending rigidity and the clamped end slopes give $\kappa[1-w^{-1}]_0^L=0$. These manipulations are exact at every slope for which the graph remains regular.

Define $\Pi=\partial\mathscr L/\partial y'=\kappa r y'/w^5$. The slope equation is equivalent to
\begin{equation}
 \begin{aligned}
y'&=\frac{\Pi w^5}{\kappa r},\\
\Pi'&=-\frac{5\Pi^2yw^3}{2\kappa r}
+\frac{\kappa y(2+y^2)}{2rw^3}
+\frac{\sigma ry}{w}-\frac{\kappa c_\alpha y^2}{w^2}.
 \end{aligned}
\end{equation}
The boundary data are regularity at the center, $y(0)=0$, the clamped frame slope $y(L)=0$, and continuity of $y$ at $R$. The height follows from $h(r)=-\int_r^L y(u)\,du$. Because the center height is free and there is no transverse load, the reduced problem has zero axial point force.

At the moving interface, let $\zeta$ denote the total variation of $y_R$. Then $\delta y_\alpha(R)=\zeta-y_\alpha'(R)\delta R$. The two remaining coefficients of the energy variation are
\begin{align}
[\Pi]+\mathscr B_{,y}&=0,
&[\mathscr L-\Pi y']+\mathscr B_{,R}&=0.
\label{eq:exactmovingboundary}
\end{align}
Substituting Eqs.~\eqref{eq:exactradialL} and \eqref{eq:exactradialB} gives
\begin{align}
\Pi_A-\Pi_B+\frac{\Delta\kb\,y_R}{w_R^3}
-\frac{\kappa cR}{w_R^2}&=0,
\label{eq:exactmoment}\\
\tau-\kappa c y_R
-\frac{\kappa R}{2w_R^5}
\big[(y_A')^2-(y_B')^2\big]&=0.
\label{eq:exactradius}
\end{align}
They coincide with the geometric moment and conormal conditions after multiplication by the corresponding metric factors. The normal-force condition follows from the bulk equations and the zero axial force; its geometric expression is also evaluated independently in the numerical calculation.

Shooting from a regular-center expansion determines the unknown center curvature and interface radius. A separate collocation calculation solves the two-domain boundary-value problem with both quantities as unknown parameters. For $q=1$, $t=0.04$, and $\delta=0.2$, the results are given in Table~\ref{tab:nonlinear}. The two methods differ in radius by less than $2.2\times10^{-12}L$. The algorithms use SciPy integration routines \cite{Virtanen2020}. 

The Gaussian-rigidity comparison retains the direction of the response found in the quadratic theory. The common Gaussian rigidity can be chosen as $\kb_B=-\kappa$, with $\kb_A=(-1+d)\kappa$; both phase values then lie in $(-2\kappa,0)$ for the reported contrasts. A common shift does not change this graph calculation because $\int_\Sigma K\dA=0$ under the regular-center and clamped-slope conditions.

At fixed $q,d,t$, independently solved equilibria with $\delta=0.4,0.2,0.1,0.05,0.025$ give radius corrections of order $\delta^2$ and center-height corrections of order $\delta^3$ relative to the quadratic theory. These powers follow the symmetry and scaling of the graph expansion. 

\section{Joint equilibrium of a diffuse composition interface and membrane shape}
\label{diff:sec:main}
The expansion of the coupled diffuse equations used below is given in Appendix~\ref{app:diffuse-algebra}.

\begin{figure*}[t]
\centering
\includegraphics[width=\textwidth]{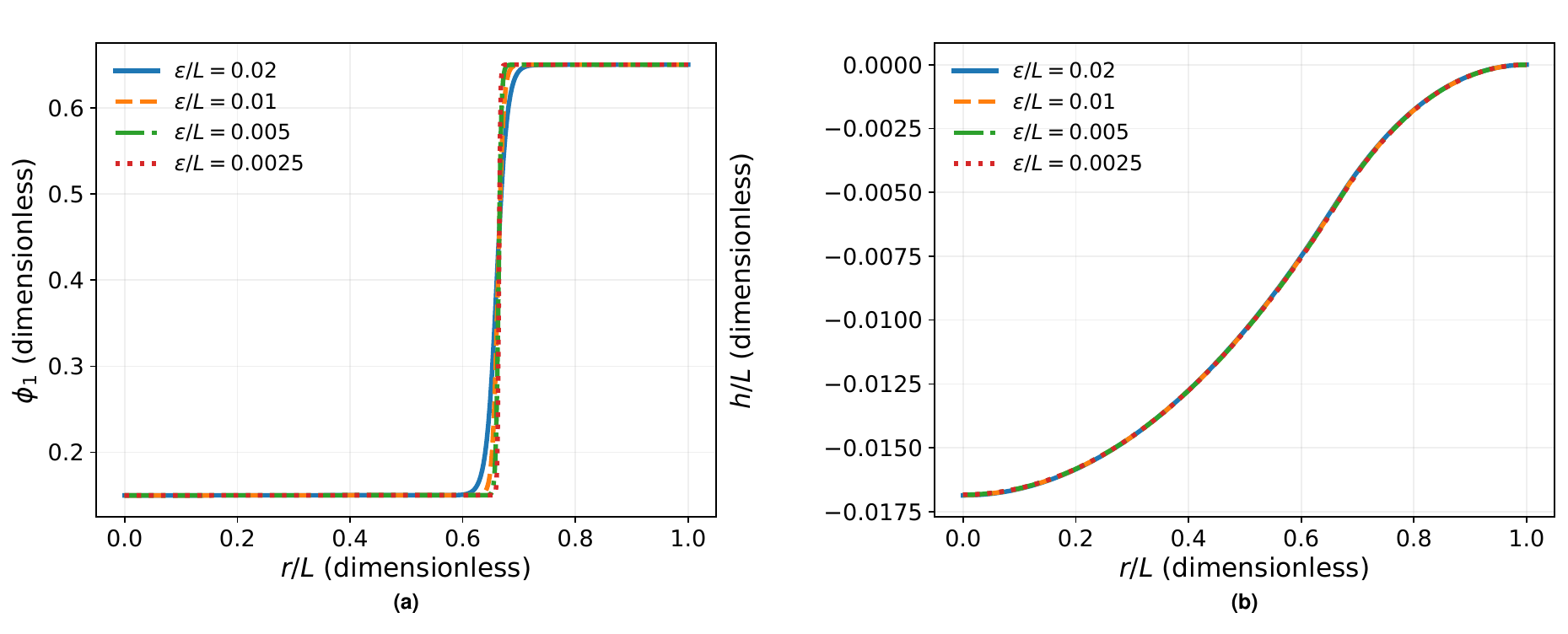}
\caption{Simultaneous composition and shape equilibria for
$\alpha=d=0$, $\delta=0.2$, $\sigma L^2/\kappa=1$, and
$\widehat\tau_*=0.0192$. (a)~Equilibrium composition. The composition profile narrows while its location
is determined by the coupled boundary-value equations. (b)~Equilibrium membrane shape. The membrane height is computed from the simultaneously determined slope using $h(L)=0$.
All axes give dimensionless quantities.}
\label{diff:fig:joint-profiles}
\end{figure*}

The composition metric can also be used directly in a shape calculation before
the interface is replaced by a line.  We retain the same ternary potential and
gradient matrix and use the coordinates $u=\phi_1$ and $\upsilon=\phi_2-f(u)$.
All lengths in this section are measured in the frame radius $L$ and all
energies in the bending rigidity $\kappa$.  The dimensionless gradient and
potential scale is $\widehat\tau_*$, meaning the dimensional scale multiplied by
$L/\kappa$, and the width parameter is $e=\epsilon/L$.
Define
\begin{align}
\vartheta_c(u)&=\frac{u-a}{b-a},&
S(u)&=1-3\vartheta_c(u)^2+2\vartheta_c(u)^3,\notag\\
c(u)&=\delta S(u),&
\bar k(u)&=\bar k_B+d S(u),\\
g_{\rm bulk}(u)&=-\frac12c(u)^2,&
\widehat\tau_* &=0.48\delta^2.\notag
\end{align}
Here $\delta=c_A L$ and $d=(\bar\kappa_A-\bar\kappa_B)/\kappa$.
The reservoir tension is $\sigma L^2/\kappa=1$.
The polynomial defines $S$ on $a\leq u\leq b$.
Extend it as one for $u\leq a$ and zero for $u\geq b$.
It is continuously differentiable, takes values in $[0,1]$, and has zero
derivative at both wells.  Choose $\bar k_B=-1$; the tested contrasts
$d=-0.5,0,0.5$ then place both phase moduli and the entire interpolation
strictly between $-2$ and zero.  The local offset $g_{\rm bulk}$ makes the flat bulk phases have the
same grand-potential density.  This is an equilibrium model with prescribed
chemical potentials; no additional total-composition constraint is imposed
in this example.

The transverse composition field can be determined exactly.  In the
coordinates $(u,\upsilon)$ its entire contribution is
\begin{equation}
\frac{F_{\upsilon}}{\kappa}=\frac{\widehat\tau_*}{2}\int_\Sigma
\left[e|\nabla_s \upsilon|^2+\frac\beta e \upsilon^2\right]\,\mathrm dA.
\label{diff:eq:transverse-energy}
\end{equation}
With natural zero normal derivative at the frame, its Euler equation
multiplied by $\upsilon$ and integrated over the surface gives
$e\int|\nabla_s \upsilon|^2+\beta e^{-1}\int \upsilon^2=0$.
Since $\beta>0$, the unique solution is $\upsilon=0$.
All computed fields lie strictly inside the composition simplex. Consequently, solving for $u$ and the membrane shape on this branch solves the full ternary constitutive model with two independent composition fields.  The relation $\phi_2=f(u)$ is selected
by the energy and is not imposed as an additional composition constraint.

Write the axisymmetric graph as $h(r)$, put $y=h'(r)$ and $w=\sqrt{1+y^2}$, and impose
\begin{equation}
\begin{gathered}
h(1)=0,\ y(1)=0,\ y(0)=0,\
u'(0)=u'(1)=0.
\end{gathered}
\label{diff:eq:boundary-conditions}
\end{equation}
The origin conditions are radial smoothness conditions.  At the frame,
$u'(1)=0$ is the natural composition condition.
After expanding the mean-curvature square and integrating its common
cross term, the exact excess energy $F=F_{\rm total}-\pi\sigma L^2$ is
\begin{align}
\frac{F}{2\pi\kappa}
&=\int_0^1\mathcal L(r,y,y',u,u')\,\mathrm dr,
\label{diff:eq:radial-energy}\\
\mathcal L
&=\frac{r(y')^2}{2w^5}+\frac{y^2}{2rw}+r(w-1)
\nonumber\\*
&\quad-c(u)\left(\frac{ry'}{w^2}+y\right)
+dS(u)\frac{yy'}{w^3}
\nonumber\\*
&\quad+r\widehat\tau_*\left[
\frac{e g_\alpha(u)^2(u')^2}{2w}
+\frac{wU_0(u)}e\right],
\label{diff:eq:radial-L}.
\end{align}
with $U_0(u)=8(u-a)^2(b-u)^2$. No expansion in the graph slope is made in this expression. The term proportional to $d$ is the variable Gaussian-rigidity energy. The constant part $\bar k_B$ integrates to zero for the stated clamped frame. The composition-gradient term and local potential contain the reciprocal factors $w^{-1}$ and $w$ required by the surface metric and area element.

\begin{figure*}[t]
\centering
\includegraphics[width=\textwidth]{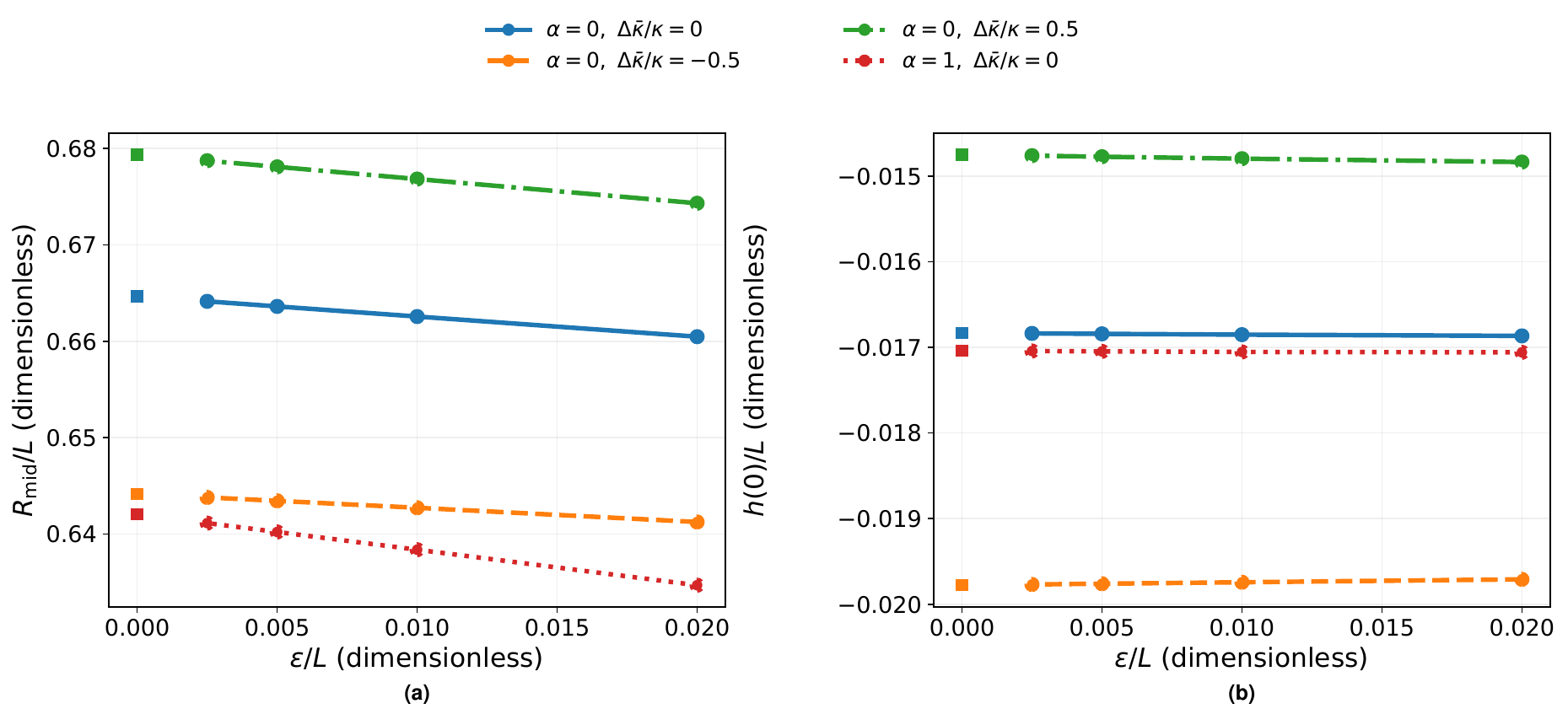}
\caption{Diffuse-interface equilibria and independently solved sharp-domain
equilibria. Circles show the coupled diffuse solutions at four positive
widths. Squares at zero width show the full geometric domain solutions.
The two panels give (a)~Equilibrium domain radius, measured where $u=(a+b)/2$, and (b)~Equilibrium center height.
The parameters are $\delta=0.2$, $\sigma L^2/\kappa=1$, and
$\widehat\tau_*=0.0192$; the legend specifies $\alpha$ and $d$.
All axes give dimensionless quantities.}
\label{diff:fig:domain-comparison}
\end{figure*}

The two Euler--Lagrange equations of Eq.~\eqref{diff:eq:radial-energy} were
solved together.  The radius of the domain was obtained afterward from
$u(R_{\rm mid})=(a+b)/2$; it was not prescribed in the boundary conditions. The simultaneous composition and shape profiles at $(\alpha,d)=(0,0)$ are shown in Fig.~\ref{diff:fig:joint-profiles}.
The calculation used $\delta=0.2$ and
$\epsilon/L=0.02,0.01,0.005,0.0025$ for
$(\alpha,d)=(0,0),(0,-0.5),(0,0.5),(1,0)$.
At $\alpha=d=0$, the radii were
$0.6605$, $0.6626$, $0.6636$, and $0.6641$.
The independently solved sharp-domain radius is $0.6647$.
The corresponding center heights were
$-0.016865$, $-0.016851$, $-0.016841$, and $-0.016836$, compared with the sharp-domain value $-0.016830$.

The effect of the gradient matrix survives the removal of the interface
width.  Changing $\alpha$ from zero to one increases the exact line tension
from $0.0016\kappa/L$ to $0.00224\kappa/L$, while leaving $U$, the two bulk
compositions, and the curvature coefficients fixed.
The sharp-domain radius decreases from $0.6647L$ to $0.6421L$,
and the magnitude of the center displacement increases from $0.01683L$
to $0.01704L$.
At the smallest explicitly resolved width, the diffuse-model radius for
$\alpha=1$ is $0.6411L$.
The data therefore connect a specified change in composition-gradient
elasticity to both the domain size and membrane displacement.

The numerical branch also approaches the corresponding domain equilibrium
for positive and negative Gaussian-rigidity contrast, as shown in
Fig.~\ref{diff:fig:domain-comparison}.  These are solutions of the full
composition and graph equations in the axisymmetric class.  The
fixed-surface theorem addresses the energy limit under its own stated
assumptions; the present calculation separately follows a family of
joint shape-composition equilibria.

\section{Discussion}

\subsection{Composition-space control of line tension}

The ternary model identifies the minimizing composition path rather than assuming it. The transverse coordinate $\upsilon$ measures departure from the curved valley, and positive energy selects $\upsilon=0$. The global path estimate then establishes both the minimizing curve and its integrated cost. The parameter $\alpha$ changes only the longitudinal gradient cost, leaving the wells and coexistence potential fixed. The exact linear relations for $\widehat\tau_\alpha$ and $w_{10-90}$ therefore describe a controlled constitutive transformation, not a fit to a single profile. Their ratio $w_{10-90}/\widehat\tau_\alpha=12\ln9$ in these dimensionless units is independent of $\alpha$, so a measured interface width fixes the line tension and vice versa.

The narrow-layer scaling gives these relations a geometric meaning. Physical transition width is proportional to $\epsilon$, whereas integrated line energy remains finite. Equipartition equates the local gradient and potential contributions along a stationary profile. After minimization, the concentrated stress acts tangent to the limiting interface and its first variation is the line-tension work. This links the composition-space metric to a measurable mechanical coefficient. The locked ratio $w_{10-90}/\widehat\tau_\alpha=12\ln9$ suggests a direct experimental calibration: a measured interface width fixes the equilibrium line tension without any profile fitting. In real mixtures the longitudinal control parameter $\alpha$ has concrete material counterparts, such as composition-dependent stiffening of the gradient cost by cholesterol-like additives, so the predicted radius and deflection shifts provide testable signatures of composition-gradient elasticity.

\subsection{Distinct mechanical roles of Gaussian-rigidity contrast}

The Gaussian-rigidity contrast produces a different boundary distribution. Its moment acts on $\partial_\nu v$, while its force contribution acts on $v$ after integration along the closed curve. A cylindrical reference surface retains a finite line moment even when $K=0$. Gauss--Bonnet provides the complementary energy form: at fixed phase topology, the contrast weights an integral of geodesic curvature rather than interface length. It therefore cannot, in general, be absorbed into the composition-generated line tension.

The three transmission conditions retain this separation. The moment condition contains $[\kb]k_n$, the normal-force condition contains $[\kb]\partial_st_g-\tau k_n$, and the in-surface condition contains $-\tau k_g$. Rotation compatibility supplies $[mk_\nu]$ when a moving interface crosses different one-sided curvatures. The transport and free-edge formulations of Ref.~\cite{PaperII} use the same cofactor structure, while Ref.~\cite{PaperI} supplies its general geometric variation.

\subsection{Scaling from constitutive parameters to domain shape}

The circular equilibrium converts the two material controls into radius and deflection. At fixed radius, Bessel solutions determine the interface slope and minimized shape energy. The subsequent radius stationarity condition introduces line tension through $2tx$ and Gaussian-rigidity contrast through $\mathscr D$. Changing $\alpha$ from zero to one raises line tension by $40\%$ and decreases the full-geometry radius by approximately $3.40\%$ for $d=0$. Increasing $d$ from $-0.5$ to $0.5$ instead decreases interface inclination and the magnitude of center deflection for the reported parameters.

The finite-slope calculations provide additional scaling relations. Radius corrections scale as $\delta^2$, and center-height corrections scale as $\delta^3$ within the computed graph family. The diffuse-interface solutions approach independently solved sharp-domain equilibria as width decreases. Together, these results form a quantitative chain from composition matrix to line tension and then to membrane shape. The exponents obtained here belong to explicitly defined constitutive and geometric families; the variational structures apply to general smooth material functions.

\section{Conclusions}

This work establishes composition-gradient elasticity as an independent control of membrane domain mechanics. An exactly calibrated ternary model gives a globally minimizing curved path and the exact relations $\widehat\tau_\alpha=(1+0.4\alpha)/12$ and $w_{10-90}=(1+0.4\alpha)\ln9$. The same parameter change produces a quantitative response in full-geometry domain radius and center deflection.

The general analysis separates composition-generated line tension from Gaussian-rigidity line work. It supplies the fixed-surface domain energy, the concentrated interfacial stress, the Gaussian line moment and force, and the three natural transmission conditions. Small-slope analytics, independent minimization, full-geometry boundary-value solutions, and diffuse-interface calculations connect these results without replacing one formulation by another.

The resulting framework provides constitutive-independent geometric equations together with explicit model scaling laws. It makes composition-space path optimization a direct route to controlling domain shape and distinguishes that control from the mechanical action of Gaussian-rigidity contrast. The companion articles supply the general first variation and the transport-compatible boundary conditions used throughout this construction \cite{PaperI,PaperII}.



\appendix
\renewcommand{\thesection}{\Alph{section}}
\setcounter{section}{0}
\renewcommand{\theequation}{\Alph{section}.\arabic{equation}}
\renewcommand{\theHequation}{\Alph{section}.\arabic{equation}}
\renewcommand{\thefigure}{\Alph{section}.\arabic{figure}}
\renewcommand{\theHfigure}{\Alph{section}.\arabic{figure}}

\setcounter{section}{1}
\setcounter{equation}{0}
\section{Appendix A: Index-by-index variation of the gradient energy}
\label{app:gradient-algebra}

This appendix records the relabeling steps in Eq.~\eqref{eq:christoffelvariation}. Begin with
\begin{equation}
\nabla_i(\Gamma_{ab}\nabla^i\phi_b)
=\Gamma_{ab}\D\phi_b
+\Gamma_{ab,c}\nabla_i\phi_c\nabla^i\phi_b.
\label{app:gradient-divergence}
\end{equation}
The gradient part of $\mathcal E_a$ is therefore
\begin{align}
\mathcal E_a^{\rm gr}
=
-\Gamma_{ab}\D\phi_b
-\Gamma_{ab,c}\nabla_i\phi_b\nabla^i\phi_c
+\frac12\Gamma_{bc,a}\nabla_i\phi_b\nabla^i\phi_c,
\label{app:gradient-three-terms}
\end{align}
where the last two indices in the middle term were interchanged. Because the product $\nabla_i\phi_b\nabla^i\phi_c$ is symmetric in $b$ and $c$, only the symmetric part of its matrix coefficient contributes:
\begin{equation}
\Gamma_{ab,c}\nabla_i\phi_b\nabla^i\phi_c
=\frac12(\Gamma_{ab,c}+\Gamma_{ac,b})
\nabla_i\phi_b\nabla^i\phi_c.
\label{app:gradient-symmetrization}
\end{equation}
Substitution gives
\begin{align}
\mathcal E_a^{\rm gr}
=
-\Gamma_{ab}\D\phi_b
-A_{abc}\nabla_i\phi_b\nabla^i\phi_c.
\label{app:gradient-final}
\end{align}
No symmetry of $A_{abc}$ in its first two indices is assumed. The relevant symmetry is in the last two indices, which contract with the symmetric gradient product.

For completeness, the connection form follows after multiplication by $\Gamma^{da}$:
\begin{align}
\Gamma^{da}\Gamma_{ab}\D\phi_b=\D\phi_d.
\label{app:connection-raised}
\end{align}
The composition equations can then be written as
\begin{equation}
\D\phi_d+\Gamma^{da}A_{abc}
\nabla_i\phi_b\nabla^i\phi_c
=\Gamma^{da}(G_{,a}-\mu_a).
\label{app:composition-raised}
\end{equation}
This form separates the surface Laplacian from the quadratic composition-gradient term without approximating the matrix by a constant.

\setcounter{section}{2}
\setcounter{equation}{0}
\section{Appendix B: Detailed ternary quadrature and global path estimate}
\label{app:ternary-algebra}

The global estimate uses two elementary inequalities. For real nonnegative quantities $P,Q,X,Y$,
\begin{equation}
\sqrt{P^2+Q^2}\sqrt{X^2+Y^2}\geq PX,
\label{app:cauchy-nonnegative}
\end{equation}
because squaring both sides gives $(P^2+Q^2)(X^2+Y^2)-P^2X^2=P^2Y^2+Q^2X^2+Q^2Y^2\geq0$. Set $P=4|d_0|$, $Q=\sqrt{\beta}|\upsilon|$, $X=g_\alpha|\dot u|$, and $Y=|\dot\upsilon|$. Then
\begin{align}
\mathcal L_U
&\geq4\int|d_0(u)|g_\alpha(u)|\dot u|\,\mathrm dt.
\label{app:path-first-bound}
\end{align}
To include backtracking, define a primitive $\mathscr H$ by
\begin{equation}
\mathscr H'(u)=4|d_0(u)|g_\alpha(u).
\label{app:primitive-definition}
\end{equation}
For any absolutely continuous path, the fundamental theorem and the inequality $\int|\mathscr H'(u)\dot u|\,dt\geq|\int\mathscr H'(u)\dot u\,dt|$ give
\begin{align}
4\int|d_0(u)|g_\alpha(u)|\dot u|\,\mathrm dt
&=\int|\mathscr H'(u)\dot u|\,\mathrm dt
\nonumber\\*
&\geq|\mathscr H(u(1))-\mathscr H(u(0))|
\nonumber\\*
&=4\int_a^b d_0(u)g_\alpha(u)\,\mathrm du.
\label{app:path-primitive-bound}
\end{align}
On $a\leq u\leq b$, $d_0\geq0$, so the monotone valley path has $\upsilon=\dot\upsilon=0$ and attains every inequality.

The profile quadrature starts from
\begin{equation}
\frac{dz}{du}=\frac{1+\alpha u}{4(u-a)(b-u)}.
\label{app:profile-start}
\end{equation}
Integration from the midpoint $u_0=(a+b)/2$ gives
\begin{align}
4Dz={}&(1+\alpha a)[\ln(u-a)-\ln(D/2)]
\nonumber\\*
&-(1+\alpha b)[\ln(b-u)-\ln(D/2)],
\label{app:profile-integrated}
\end{align}
which is Eq.~\eqref{metric:eq:ternary-profile-implicit}. The integration constant is zero because both logarithmic arguments equal one at $u=u_0$.

For the line tension, use $u=a+D\vartheta_c$ and $d_0=D^2\vartheta_c(1-\vartheta_c)$. Then
\begin{align}
\widehat\tau_\alpha
={}&4D^3\int_0^1\vartheta_c(1-\vartheta_c)[1+\alpha a+\alpha D\vartheta_c]\,\mathrm d\vartheta_c\nonumber\\*
={}&\frac{D^3}{3}[2+\alpha(a+b)].
\label{app:tension-polynomial}
\end{align}
Since $D=0.5$ and $a+b=0.8$, this becomes $(1+0.4\alpha)/12$.

\setcounter{section}{3}
\setcounter{equation}{0}
\section{Appendix C: Algebra of the exact circular-domain energy}
\label{app:graph-algebra}

The exact graph identities can be combined without a slope expansion. From Eq.~\eqref{eq:exactgraphgeometry},
\begin{align}
rwJ^2
=
\frac{r(y')^2}{w^5}+\frac{2yy'}{w^3}+\frac{y^2}{rw}.
\label{app:graph-square}
\end{align}
Multiplication by $\kappa/2$ gives the three terms in the bending density. The middle term has the primitive
\begin{equation}
\frac{d}{dr}\left(1-\frac1w\right)
=\frac{yy'}{w^3},
\label{app:graph-primitive}
\end{equation}
so its integral over the complete graph is $[1-w^{-1}]_0^L=0$.

The preferred-curvature term in phase $A$ is integrated by parts as
\begin{equation}
\begin{aligned}
-\kappa c\int_0^R\left(\frac{ry'}{w^2}+y\right)dr
=
&-\kappa cR\arctan y_R \\
&+\kappa c\int_0^R(\arctan y-y)\,dr.
\label{app:spontaneous-parts}
\end{aligned}
\end{equation}
The first equality uses $d(r\arctan y)/dr=\arctan y+ry'/w^2$. Adding the exact Gaussian boundary term and $\tau R$ produces Eq.~\eqref{eq:exactradialB}.

To derive the moving-boundary conditions, let $\zeta$ be the total variation of $y_R$. The fixed-coordinate endpoint variations satisfy
\begin{equation}
\delta y_\alpha(R)=\zeta-y_\alpha'(R)\delta R.
\label{app:moving-slope}
\end{equation}
The variation of an integral with a moving endpoint is
\begin{align}
\delta\int_{r_1}^{r_2}\mathscr L\,dr
={}&\int_{r_1}^{r_2}
(\mathscr L_y-\partial_r\mathscr L_{y'})\delta y\,dr
\nonumber\\*
&+[\mathscr L_{y'}\delta y]_{r_1}^{r_2}
+[\mathscr L\,\delta r]_{r_1}^{r_2}.
\label{app:moving-integral}
\end{align}
On a stationary bulk solution the integral term vanishes. At the interface, the coefficients of $\zeta$ and $\delta R$ are respectively
\begin{align}
[\Pi]+\mathscr B_{,y},
\qquad
[\mathscr L-\Pi y']+\mathscr B_{,R}.
\label{app:moving-coefficients}
\end{align}
For the second coefficient, the common terms cancel as
\begin{align}
[\mathscr L-\Pi y']
=
-\frac{\kappa R}{2w_R^5}[(y')^2]
+\kappa c(\arctan y_R-y_R).
\label{app:hamiltonian-jump}
\end{align}
Adding $\mathscr B_{,R}=\tau-\kappa c\arctan y_R$ cancels the two arctangent terms and leaves Eq.~\eqref{eq:exactradius}.

\setcounter{section}{4}
\setcounter{equation}{0}
\section{Appendix D: Expansion of the coupled diffuse equations}
\label{app:diffuse-algebra}

The radial diffuse density in Eq.~\eqref{diff:eq:radial-L} has two momenta,
\begin{equation}
\begin{aligned}
\mathscr P_y={}&\frac{ry'}{w^5}-\frac{c(u)r}{w^2}
+dS(u)\frac{y}{w^3},\\
\mathscr P_u={}&\frac{r\widehat\tau_*eg_\alpha(u)^2u'}{w}.
\end{aligned}
\end{equation}
Their Euler equations are
\begin{equation}
\frac{d\mathscr P_y}{dr}=\mathcal L_y,
\qquad
\frac{d\mathscr P_u}{dr}=\mathcal L_u.
\label{app:diffuse-euler}
\end{equation}
When $\mathscr P_y$ is differentiated, the terms containing $c(u)$ and $dS(u)$ must be differentiated both through their explicit graph dependence and through $u(r)$:
\begin{equation}
\begin{aligned}
\frac{d}{dr}\left[-\frac{cr}{w^2}\right]
={}&-\frac{c_ur u'}{w^2}-\frac{c}{w^2}
+\frac{2cryy'}{w^4},\\
\frac{d}{dr}\left[dS\frac{y}{w^3}\right]
={}&dS_uu'\frac{y}{w^3}
+dS\frac{y'(1-2y^2)}{w^5}.
\end{aligned}
\end{equation}
The two terms in the final line and the two terms in $\mathcal L_y$ with the same form cancel when $d\mathscr P_y/dr=\mathcal L_y$ is assembled. The remaining preferred-curvature coefficients combine as
\begin{equation}
-\frac{c}{w^2}-(-c)
=\frac{cy^2}{w^2},
\label{app:diffuse-c-combine}
\end{equation}
with the sign moved to the right-hand side in the final differential equation. The two algebraic graph terms combine as
\begin{equation}
\frac{y}{rw}-\frac{y^3}{2rw^3}
=\frac{y(2+y^2)}{2rw^3}.
\label{app:diffuse-y-combine}
\end{equation}

For the composition equation, direct differentiation gives
\begin{align}
\frac{d\mathscr P_u}{dr}
={}&\widehat\tau_*e\left[
\frac{g^2u'}{w}
+\frac{2rgg_u(u')^2}{w}
+\frac{rg^2u''}{w}
-\frac{rg^2u'yy'}{w^3}\right].
\label{app:diffuse-Pu-derivative}
\end{align}
The local derivative $\mathcal L_u$ supplies another term $r\widehat\tau_*egg_u(u')^2/w$ with a minus sign in the Euler equation. After subtraction, one factor $r\widehat\tau_*egg_u(u')^2/w$ remains. Division by $r\widehat\tau_*eg^2/w$ therefore gives the coefficient $-g_u(u')^2/g$ in the equation for $u''$. The remaining terms are
\begin{align}
u''={}&-\frac{u'}r+\frac{yy'}{w^2}u'
-\frac{g_u}{g}(u')^2+\frac{w^2U_{0,u}}{e^2g^2}
\nonumber\\*
&-\frac{c_u}{\widehat\tau_*eg^2}
\left(\frac{y'}w+\frac{yw}r\right)
+\frac{dS_u}{\widehat\tau_*eg^2}\frac{yy'}{rw^2}.
\label{app:diffuse-u-final}
\end{align}
This is the composition equation solved together with the slope equation. The factors $w$ and $w^{-1}$ in these expressions come from the radial surface gradient and the area element, respectively; they are not small-slope corrections.

\end{document}